\documentclass[10pt,
superscriptaddress,
preprintnumbers,
nofootinbib,
amsmath,amssymb,
aps,
prd,
twocolumn,
floatfix
]{revtex4-2}

\usepackage[pdfpagelabels, pdfencoding=auto, psdextra]{hyperref}
\hypersetup{%
 pdfsubject=Paper,
 pdfkeywords={nuclear physics} 
 unicode = true,
 breaklinks = true,
 colorlinks = true,
 linkcolor = blue,
 menucolor = blue,
 citecolor = blue,
 urlcolor = blue
}

\usepackage{amsmath}
\usepackage[utf8]{inputenc}
\usepackage{amssymb}
\usepackage{tabularx}
\usepackage{leftindex}
\usepackage[utf8]{inputenc}
\usepackage{scalerel}
\usepackage{physics}
\usepackage{graphicx}
\usepackage{dcolumn}
\usepackage{bm}
\usepackage{slashed}
\usepackage[usenames]{xcolor}
\usepackage{appendix}
\usepackage{braket}
\usepackage[all]{hypcap}

\def\fm{\, \mathrm{fm}}

\def\MeV{\, \mathrm{MeV}}

\def\N2LO{N$^{2}$LO}

\def\fpp{\mathbf{F}_{pp'}}
\def\dos{N(0)}

\definecolor{royalpurple}{RGB}{155, 48, 255}
\def\calT{\mathcal{T}}

\newcommand{\pF}{p_F}
\newcommand{\calM}{\mathcal{M}}
\newcommand{\chse}[2]{\begin{pmatrix} #1 \\ #2 \end{pmatrix}}

\newcommand{\orcid}[1]{\href{http
s://orcid.org/#1}{\includegraphics[scale=0.055]{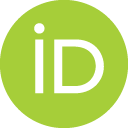}}}

\begin{document}

\title{Going beyond next-to-leading order: quantifying uncertainties in the Fermi liquid description of dense nuclear matter}

\author{Alexandra~C.~Semposki~\orcid{0000-0003-2354-1523}}
\email{semposki.1@osu.edu}
\affiliation{Department of Physics, The Ohio State University, Columbus, OH 43210, USA}
\affiliation{Center for Cosmology and AstroParticle Physics (CCAPP), The Ohio State University, Columbus, OH 43210, USA}

\author{Sudhanva~Lalit~\orcid{0000-0001-7758-492X}}
\email{lalit@frib.msu.edu}
\affiliation{Facility for Rare Isotope Beams, Michigan State University, East Lansing, MI 48824, USA}

\author{Mia~Kumamoto~\orcid{0009-0004-9515-9213}}
\email{mkumamoto@berkeley.edu}
\affiliation{Network for Neutrinos, Nuclear Astrophysics, and Symmetries (N3AS), University of California Berkeley, Berkeley, CA 94720, USA}
\affiliation{Department of Physics \& Astronomy and Institute of Nuclear and Particle Physics (INPP), Ohio University, Athens, OH 45701, USA}

\date{\today}

\begin{abstract}
    Fermi liquid theory provides a description of degenerate fermionic matter at low temperature. In this work, we extend the Sommerfeld expansion of Fermi liquid theory in temperature from next-to-leading order to next-to-next-to-leading order, allowing us to access enough orders to perform uncertainty quantification on the series. We apply this extended prescription to a beyond mean field theory equation of state, and quantify the uncertainties from all missing higher orders by employing the BUQEYE truncation error model to the entropy density. This produces statistically rigorous, order-by-order uncertainties that can then be propagated to subsequently computed thermal properties; to demonstrate this we calculate the thermal energy. We compare our results with those of the full two-loop mean field calculation as a proof-of-principle of our workflow, establishing the regime of validity in baryon density and temperature of the temperature expansion within the BUQEYE model. To improve the convergence of Fermi liquid theory at high temperatures relevant for supernovae and neutron star merger calculations, we apply the Borel resummation method to the series, again assessing the truncation error via the BUQEYE model, yielding rigorous uncertainty estimates for the entire neutron star core up to temperatures of 40 MeV.
\end{abstract}

\maketitle

\section{Introduction}

Constraining the dense matter equation of state (EOS) at finite temperature is critical for understanding strongly interacting matter in extreme astrophysical environments. Recent achievements in both multi-messenger astronomy~\cite{LIGOScientific:2017vwq, LIGOScientific:2018cki, Miller:2019cac, Miller:2021qha, Riley:2019yda, Riley:2021pdl, Choudhury:2024xbk} and rigorous uncertainty quantification (UQ) for nuclear models via Bayesian methods~\cite{Phillips:2020dmw, Melendez:2019izc, Agarwal:2025ezo} have ushered in an era of precision in nuclear physics and led to rigorous constraints on the zero-temperature EOS near saturation density~\cite{Drischler:2020hwi, Drischler:2020yad, Drischler:2024ebw, Gottling:2025ohe, Lee:2026pci}. At finite temperatures, precise knowledge of the EOS is crucial for modelling core-collapse supernovae (CCSNe) and binary neutron star (BNS) mergers~\cite{Brown:2024rml, Chatziioannou:2024tjq}, determining the existence of a QCD critical point~\cite{MUSES:2023hyz}, and understanding the matter formed in heavy-ion collisions~\cite{Lovato:2022vgq, Sorensen:2023zkk, Yao:2023yda}. 

Landau's Fermi liquid theory (FLT) is a well-established framework for studying degenerate interacting fermionic matter at finite temperatures. FLT was originally developed to characterize cold condensed-matter systems, in particular $^3$He~\cite{Landau:1956zuh, Baym:1991}, and has been successfully applied to describe the dense nuclear matter that makes up the cores of neutron stars~\cite{Constantinou2014,Constantinou:2016hvf,FrimanWeise2019, Alp:2025wjn}. At low temperatures, nuclear interactions have been analysed in the FLT framework to study the equation of state of pure neutron matter (PNM)~\cite{Holt:2011eg, Holt:2011yj, Holt:2012yv, Friman:2012ft, FrimanWeise2019}, the effects of central and non-central quasiparticle interactions on the superfluid gap~\cite{Schwenk:2002fq, FrimanSchwenk2004, Kumamoto:2024muw}, and transport in neutron stars~\cite{Schmitt:2017efp, Shternin:2022fii, Li:2024iqt, Li:2025cjm} (see Refs.~\cite{Friman:2012ft} and~\cite{Schmitt:2017efp} for reviews). For isolated neutron stars that are more than a few seconds old, core temperatures remain below 1 MeV, whereas typical Fermi energies are several tens of MeV or higher. Hence, treating neutron star matter as a system of cold fermions is a reasonable point around which to perform an expansion. 

In contrast, global temperatures can exceed 10 MeV in both CCSNe and BNS mergers~\cite{Perego:2019adq}. To describe the dynamics of the neutron-dripped phase in the inner crusts of neutron stars in accreting X-ray binaries, finite-temperature effects must also be considered, owing to the relatively low Fermi energy of free neutrons in this region~\cite{Chamel:2015oqa}. Finite temperature extensions of FLT have been applied in these contexts to study the effects of thermal fluctuations on the EOS and transport phenomena in astrophysical environments~\cite{Constantinou2015, Zhang2016, Constantinou:2016hvf, Biswas:2026wph}. 

In spite of much theoretical work, EOS uncertainties remain a major source of uncontrolled error in modern simulations of CCSNe and BNS mergers. Current computational limitations prevent a broad study of the model space of nuclear dynamics across the wide range of densities and temperatures relevant for studying these objects, emphasizing the need for theoretical predictions that include rigorous uncertainty estimates. A framework such as FLT, which does not rely on an explicit representation of the underlying nuclear interaction, is particularly valuable in light of recent evidence that several widely used classes of nuclear models fail to meaningfully span the allowed EOS model space~\cite{Zhao:2026qwb}.

Finite temperature effects in FLT are typically studied within the context of the Sommerfeld expansion, in which the standard Fermi-Dirac (FD) distribution is expanded in powers of temperature around the reference state of a filled Fermi sea, with a sharp cutoff at the Fermi energy~\cite{Landau:1980mil}. The Sommerfeld expansion is often employed to avoid costly computations of exact Fermi integrals; for the study of FLT it is also advantageous as FLT is formally only a description of excitations around the Fermi surface. As such, uncertainty estimates of higher orders in the Sommerfeld expansion are valuable to studies employing the series. Recent works employ the leading order (LO) and next-to leading order (NLO) contribution~\cite{Constantinou2015, Constantinou:2016hvf} to this expansion, finding that the NLO term converges well at small finite temperatures to exact results~\cite{Constantinou:2016hvf}. This order-by-order expansion of the FLT series suggests a rigorous treatment of uncertainties using the Bayesian Uncertainty Quantification: Errors for your EFT (BUQEYE) truncation error model~\cite{Melendez:2019izc}. This technique enumerates the contributions to the truncation error of all missing higher order terms in the series expansion of a given observable of interest, producing an uncertainty band encompassing this error. This method has been used to quantify the truncation error of the EOS from chiral effective field theory ($\chi$EFT)~\cite{Drischler:2020hwi, Drischler:2020yad} and perturbative QCD~\cite{Semposki:2024vnp, Semposki:2025etb}. 

In this work, we compute the next-to-next-to-leading order (\N2LO) FLT contribution and apply the BUQEYE framework to the entropy density expansion to quantify uncertainties and assess the Sommerfeld expansion's breakdown and divergence in density and temperature. We employ a hadronic relativistic beyond-mean field theory EOS as a proof-of-principle example, allowing us to compare the FLT and BUQEYE results with exact calculations. We also quantify the uncertainties of the thermal energy and provide equations for computing the thermal pressure, chemical potential, heat capacities, and thermal index. These quantities are necessary to understand finite temperature properties of dense matter, including cooling, transport, and oscillation modes, and the BUQEYE model enables quick UQ of these properties.

Nevertheless, the Sommerfeld expansion has several shortcomings. The coefficients of the expansion are calculated by assuming negligible contributions from particles at threshold, introducing errors not associated with truncation of the series. For large temperatures, we rectify this shortcoming by including even derivatives and modifying the Sommerfeld coefficients. Additionally, the Sommerfeld expansion is asymptotic; beyond an optimal order, additional terms worsen the approximation at a given temperature and density. At the highest temperatures relevant to the study of BNS mergers ($T \lesssim 50 \MeV$), the geometric series through \N2LO breaks down and higher order BUQEYE uncertainty estimates become unreliable, especially at low densities. This difficulty can be traced back to the non-analyticity of the FD distribution in the vicinity of the origin of the complex temperature plane. As the FLT series approaches its nominal breakdown scale ($T\sim T_F$), establishing and improving the limits of theoretical control becomes essential.

To achieve this aim, we employ a Borel-resummed formulation of the Sommerfeld expansion in frequency space to improve its convergence at the temperatures relevant for CCSNe and BNS mergers. Further improvements are gained by conformally remapping frequency space to move all poles outside the expansion region around the origin. We then apply the BUQEYE model to the resulting series for the entropy density and propagate the associated uncertainties to the thermal energy, following our established workflow. This framework provides an uncertainty-quantified description of finite-temperature nuclear matter that extends theoretical predictions to the more extreme conditions encountered in nuclear astrophysics.

We begin in Sec.~\ref{sec:fltandmft} with an overview of FLT and the EOS we use to verify our calculations. In Sec.~\ref{sec:extensionN2LO} we perform the extension of FLT to \N2LO and in Sec.~\ref{sec:buqeyeflt} we quantify the uncertainties due to truncation of the series using the BUQEYE model. To improve convergence at higher temperatures, in Sec.~\ref{sec:borelflt} we perform a Borel resummation of the Sommerfeld expansion and perform the associated uncertainty quantification. We summarize our findings and discuss potential routes for future investigation in Sec.~\ref{sec:outlook}. 

In this work, we use the natural units $\hbar = c = k_B = 1$.


\section{Fermi liquid theory and the mean field equation of state}\label{sec:fltandmft}

FLT describes low-energy many-body physics via long-lived quasiparticles and their residual interactions near the Fermi surface. Rather than specifying their microscopic origin, FLT encodes interactions through quasiparticle properties and Landau parameters. These parameters may be obtained from phenomenological models or \textit{ab initio} many-body calculations~\cite{Alp:2025wjn}, provided well-defined quasiparticle excitations exist near the Fermi surface. 

For the purpose of describing neutron star matter, we take the relevant quasiparticle degrees of freedom to be neutrons and protons.
This identification assumes they remain the relevant low-energy degrees of freedom and the interacting system is adiabatically connected to a free Fermi gas. Additional degrees of freedom, such as hyperons or deconfined quarks, require an extended quasiparticle basis. Likewise, strong pairing or correlation effects can invalidate the normal Fermi-liquid description. Pairing introduces anomalous degrees of freedom and a gap at the Fermi surface, while short-range correlations can render the expansion in quasiparticle states that are simultaneous eigenstates of energy and momentum invalid. However, at the high temperatures of interest for this work, thermal effects are expected to dominate the thermodynamic behavior, while pairing effects are suppressed. We therefore restrict our analysis to the normal Fermi liquid regime.

Since FLT does not specify the microscopic interaction underlying the quasiparticle interaction, it is useful to test the finite-temperature expansion in a model for which the thermodynamics can be calculated independently and exactly. This provides a controlled benchmark against which the FLT results can be validated. To this end, we use the beyond-mean-field equation of state of Ref.~\cite{Zhang2016} for comparison. 


\subsection{Fermi Liquid Theory}
\label{sec:fltessentials}

In FLT the energy expansion about the equilibrium quasiparticle distribution~\cite{Landau:1956zuh} is given by
\begin{equation}
    \delta E = \sum_p \varepsilon_p \delta n_p + \frac{1}{2V} \sum_{pp'} \fpp \delta n_p \delta n_{p'},
\end{equation}
where $\varepsilon_p$ is the energy of a quasiparticle with momentum $p$, $\delta n_p$ denotes a variation in the occupation of the state with momentum $p$, and $\fpp$ describes an interaction between quasiparticles with momentum $p$ and $p'$. 
The energy density functional determines the thermodynamic response to Fermi surface deformations with the quasiparticle energy and interaction function obtained from its functional derivatives as 
\begin{align}
    \varepsilon_p &= \frac{\delta E}{\delta n_p}, \\
    \fpp &= V \frac{\delta^2 E}{\delta n_p \delta n_{p'}}.
\end{align}
Typically $\fpp$ is written in a partial wave basis with components $f_\ell$ and dimensionless Landau parameters $F_\ell = \dos f_\ell$ where $\dos$ is the density of states at the Fermi surface given by
\begin{equation}
    \dos = \frac{\nu m^* \pF}{2\pi^2}
\end{equation}
with $m^*$ being the Landau effective mass defined as
\begin{equation}
\label{eq:mstardef}
    m^* = \frac{\pF}{v_F} = \pF \bigg( \frac{\partial \varepsilon_p}{\partial p} \bigg)^{-1} \bigg|_{p = \pF}
\end{equation}
and $\nu$ includes any spin or flavour degeneracies not explicitly included. For nuclear matter, the spin and isospin degrees of freedom can be included by expanding the operator basis of $F_\ell$ to include antisymmetric components, yielding
\begin{equation}
    F_\ell \rightarrow F_\ell + F'_\ell \tau_1 \cdot \tau_2 + G_\ell \sigma_1 \cdot \sigma_2 + G'_\ell (\tau_1 \cdot \tau_2) (\sigma_1 \cdot \sigma_2)
\end{equation}
Thermodynamic stability requires $F_\ell >-(2\ell+1)$. We neglect non-central spin-momentum interactions~\cite{Schwenk:2002fq,FrimanSchwenk2004} restricting our analysis to the spin-independent quasiparticle interaction relevant to the bulk thermodynamics considered here. We furthermore consider only proton fraction $y_p = 0$ or $0.5$, and leave $\beta$-equilibrated matter for future studies.

At zero temperature, thermodynamic properties are encoded in the Landau parameters and properties of quasiparticles. Of particular interest here is the quasiparticle effective mass $m^*$, which follows from the dispersion relation (Eq.~\eqref{eq:mstardef}) or, equivalently, from the spin-independent $\ell = 1$ Landau parameter $F_1$
\begin{equation}
\label{eq:mstarf1}
    \frac{m^*}{\mu} = 1 + \frac{F_1}{3},
\end{equation}
where the above relation applies to relativistic systems~\cite{FrimanWeise2019}. For this work, we also require derivatives of $m^*$, which are not readily phrased in terms of Landau parameters.

Finite-temperature corrections in FLT admit a Sommerfeld expansion~\cite{Landau:1956zuh}, expressing integrals over the FD distribution in terms of derivatives at the Fermi surface:
\begin{equation}
\label{eq:sommerfeld}
\begin{split}
    \int_0^\infty \dd \varepsilon & \frac{f(\varepsilon)}{e^{(\varepsilon - \mu)/T} + 1} \simeq \int_0^\mu \dd \varepsilon f(\varepsilon) + \frac{\pi^2}{6} T^2 f'(\mu) \\
    & + \frac{7\pi^4}{360} T^4 f^{\prime \prime \prime} (\mu) + \frac{31\pi^6}{15120} T^6 f^{(5)} (\mu) + \cdots .
\end{split}
\end{equation}
We define the first three nonzero powers that appear in the degenerate limit as leading order (LO), next-to-leading order (NLO), and next-to-next-to-leading order (\N2LO). For temperature-independent $f(\varepsilon)$ where the zero temperature term does not vanish, these correspond to the first three terms of Eq.~\eqref{eq:sommerfeld}, whereas temperature-dependent functions may require the fifth-derivative term for \N2LO. Odd powers vanish due to the antisymmetry of the Sommerfeld kernel about the chemical potential, assuming integration from $-\infty$ to $\infty$.

The Sommerfeld approximation becomes asymptotically exact only in the zero-temperature limit~\cite{Dingle1957, Garoni2001}. At the highest temperatures and lowest densities considered in this work, this error can reach $10\%$ or more of the state variable in question, independent of the truncation error that results from retaining only a finite number of terms in the series. This discrepancy persists at all orders~\cite{Garoni2001} and can be corrected exactly by replacing the coefficients of the $n$-th derivative terms with
\begin{equation}
\begin{split}
    \calT_n = &  \int_{- T_F/T}^\infty \dd x \frac{x^n}{n!} \bigg[ \frac{1}{e^x + 1} - \Theta (-x) \bigg] \\
    = &2\frac{2^n - 1}{(n+1)!} \pi^{n+1} |\mathcal{B}_{n+1}| \\
    &- (-1)^n \sum_{i=0}^n \frac{(T_F/T)^{n-i}}{(n-i)!} \mathrm{Li}_{i+1} [- e^{-T_F/T}] 
\end{split}
\end{equation}
where $\mathrm{Li}_{n}$ is the $n$-th polylogarithm and $\mathcal{B}_{n+1}$ are Bernoulli numbers with $\mathcal{B}_{n+1} = 0$ for even, positive $n$ and $\mathcal{B}_2 = 1 / 6$. The first term is exactly the normal Sommerfeld coefficient and the polylogs provide the necessary correction. Since $\calT_n$ is nonzero for even $n$, additional even-derivative terms are required when this correction is significant. While we do not require and therefore do not employ these corrections in Sec.~\ref{sec:buqeyeflt}, they become crucial in Sec.~\ref{sec:borelflt}.

The $\mathcal{T}_n$ are singular at $T = 0$, with all derivatives vanishing, and thus cannot be incorporated into a conventional temperature expansion. Since this correction is purely numerical and carries no physical information or breakdown scale, we retain the $\mathcal{T}_n$ as numerical coefficients. In the temperature range of interest, $\log \calT_n / \log (T/T_F) \approx 0.5-1$ for $n = 2, 4$. We therefore count even-derivative terms as one order higher ($f^{\prime \prime} (\mu)$ first appears at NLO and so on), which also improves convergence due to their typically opposite signs relative to odd-derivative terms.

Note that it is crucial to use the full interacting Fermi temperature in the computation of $\calT_n$ defined as $T_F = \varepsilon(\pF) - \varepsilon(0)$ where $\varepsilon(p)$ is the energy of a state with momentum $p$, evaluated according to the same dispersion relation used to determine $m^*$. At the highest densities and temperatures we consider, relativistic corrections cause $T_F \approx \pF^2/2m^*$ to be an insufficiently precise approximation. Also, given a more general dispersion relation than the one produced by the nuclear model considered in this work, other momentum-dependence can render this relation invalid. For the remainder of the text, we will use $T_F = \pF^2/2m^*$ as a shorthand to describe other quantities as this is standard in the literature, but any numerical implementation of the polylogs in $\calT_n$ should take care to implement the true value of the Fermi temperature of the state around which one expands. Since we expand around a reference state with $\mu = \varepsilon(\pF)$ for $\pF$ the zero-temperature Fermi momentum and propagate thermal corrections to $\mu$ to other observables perturbatively, the relevant value is $\varepsilon(\pF) - \varepsilon(0)$.  If one instead changed the chemical potential everywhere in the formalism, one should use $\mu - \varepsilon(0)$ for $T_F$ in the evaluation of $\calT_n$.

\subsection{The Beyond Mean Field Theory EOS}\label{sec:mfteos}

The relativistic field theoretical model employed here describes nucleon interactions mediated by scalar $\sigma$, vector $\omega$, isovector $\rho$, and pseudoscalar $\pi$ mesons. It includes both mean-field contributions and two-loop exchange corrections. Although its predictive power is limited when extrapolated beyond the data constraining its couplings, its finite-temperature thermodynamics can be evaluated numerically without resorting to a Sommerfeld expansion. This makes it a useful controlled framework for assessing the accuracy of the Sommerfeld expansion in finite-temperature FLT.

The Lagrangian density for this model is given by
\begin{eqnarray}
    \mathcal{L} &=& \mathcal{L}_N + \mathcal{L}_{\rm{meson}} \\
    \mathcal{L}_N &=& \bar{N} \bigg[i\gamma^{\mu}(\partial_{\mu} + i \frac{g_{\rho}}{2}\vec{\rho}_{\mu}\cdot \vec{\tau} \nonumber \\ &+& i g_{\omega}\omega_\mu - i \frac{g_{A}}{2f_{\pi}}\gamma_5\vec{\tau}\cdot \partial_{\mu}\vec{\pi}) -
    (M - g_\sigma \sigma)\bigg] N \\
    \mathcal{L}_{\rm{meson}} &=& \frac{1}{2}\partial_{\mu}\sigma\partial^{\mu}\sigma - \left(\frac{1}{2} + \frac{\kappa_3}{3!}\frac{g_{\sigma}\sigma}{M} + \frac{\kappa_4}{4!}\frac{g_{\sigma}^2\sigma^2}{M^2} \right) m_{\sigma}^2\sigma^2 \nonumber\\
    &-&\frac{1}{4}V^{\mu\nu}V_{\mu\nu} +\frac{1}{2}m_{\omega}^2\omega_{\mu}\omega^{\mu} -\frac{1}{4}B_{\mu\nu}B^{\mu\nu}\nonumber\\ 
    &+&\frac{1}{2}m_{\rho}^2\vec{\rho}_{\mu}\cdot\vec{\rho}^{\mu} +\frac{1}{2}\partial^{\mu}\vec{\pi}\cdot \partial_{\mu}\vec{\pi} - \frac{1}{2}m_{\pi}^2\vec{\pi}\cdot\vec{\pi},
\end{eqnarray}
where
\begin{eqnarray}
    V_{\mu\nu} &=& \partial_{\mu}\omega_{\nu} - \partial_{\nu}\omega_{\mu} \\
    B_{\mu\nu} &=& \vec{\tau}(\partial_{\mu}\vec{\rho}_{\nu} - \partial_{\nu}\vec{\rho}_{\mu}) + i \frac{g_{\rho}}{2}[\vec{\rho}_{\mu}\cdot \vec{\tau}, \vec{\rho}_{\nu}\cdot \vec{\tau}]
\end{eqnarray}
are the field strength tensors and $\tau$ are the SU(2) isospin matrices. The masses used in this work are $M= 939$ MeV, $m_{\sigma}  = 550$ MeV, $m_\omega = 783$ MeV, $m_{\rho} = 770$ MeV and $m_{\pi} = 138$ MeV. The couplings $g_\sigma = 8.604$, $g_\omega = 7.522$, $g_\rho = 7.614$, $\kappa_3 = 4.84$ and $\kappa_4 = -4.47$, the pion decay constant $f_{\pi} = 93$ MeV and the nucleon axial current constant $g_A = 1.26$ are taken from Ref.~\cite{Zhang2016}.

We follow Refs.~\cite{Zhang2016,Constantinou:2016hvf} which incorporate two loop meson-exchange contributions, including those from pions, providing a more complete description of the finite-range interactions relevant to CCSNe and BNS mergers. The resulting Fock terms modify both the energy density and single-particle spectrum, introducing momentum dependence beyond the mean-field approximation. In particular, they affect the quasiparticle effective mass and its momentum dependence, which enter directly into the finite-temperature corrections in FLT. This provides a useful framework for assessing the Sommerfeld expansion in the presence of finite-range interactions. 


\section{Extending FLT to \texorpdfstring{N$^2$LO}{N2LO}} \label{sec:extensionN2LO}

To assess the impact of higher order terms, we extend the Sommerfeld expansion through \N2LO, building on the LO and NLO formalism and notation of Refs.~\cite{Constantinou2014,Constantinou:2016hvf}. The full derivation is provided in Appendix~\ref{app:extensionfull}. We employ \texttt{Mathematica} to assist with cumbersome steps of this calculation, and verify the analytic results. Throughout this section, $p_F$ refers to the Fermi momentum at zero temperature while $p_\mu$ refers to the momentum corresponding to the chemical potential. At zero temperature, $p_\mu = p_F$.

\subsection{Sommerfeld expansion in dimensionless variables}

The integral $I$ over the FD distribution is defined here as
\begin{align}
    I &= \int_{0}^{\infty} dp~g(p) f(p) = \int_{0}^{\infty} dy \frac{\phi(y)}{1 + \exp(y - \eta)},
\end{align}
where~\cite{Constantinou2014, Constantinou:2016hvf}
\begin{equation}
\begin{aligned}
    y &= \frac{\varepsilon(p, n) - U(n)}{T} = \frac{p^2}{2mT} + \frac{R(p)}{T}, \\
    \phi(y) &= \frac{\mathcal{M}(p) T g(p)}{p}, \qquad\frac{dy}{dp} = \frac{p}{\mathcal{M}(p)T}.
\end{aligned}
\end{equation}
Here, the Landau effective mass function $\mathcal{M}(p)$ is
\begin{equation}
    \mathcal{M}(p) = m \left[1 + \frac{m}{p} \frac{dR(p)}{dp}\right]^{-1},
\end{equation}
which reduces to the standard Landau effective mass at zero temperature:
\begin{equation}
    \mathcal{M}(p = p_F, T=0) = m^*.
\end{equation}
$U(n)$ contains density-dependent terms in the single-particle spectrum, while $R(p)$ contains momentum-dependent contributions, with its explicit density dependence suppressed for brevity. Since  $U(n)$ is momentum independent, it does not contribute to $m^*$. The function $g(p)$ depends on the state variable of interest, and $\phi(y)$ follows from its specific form and the relations above. For example, in a typical mean field theory, the relativistic dispersion is $\varepsilon(p) = \sqrt{p^2 + \tilde{m}^2} + U$, where $\tilde{m}$ is the Dirac effective mass, which may differ from the vacuum mass. The corresponding quantities in the non-relativistic formulation are: 
\begin{equation}
    \begin{aligned}
        y &= \frac{p^2}{2\tilde{m}T} ,  \qquad \phi(y) = \frac{\tilde{m} T g(p)}{p}; \\
        R(p) &= \frac{p^2}{2} \bigg( \frac{1}{\tilde{m}} - \frac{1}{m} \bigg) - \frac{p^4}{8\tilde{m}^3}+ \ldots\, .
    \end{aligned}
\end{equation}
In the degenerate limit ($\eta = T_F / T \gg 1$), the FD integral admits a Sommerfeld expansion, which we retain through \N2LO:
\begin{align}
\label{eq:sommerfeldexpansion}
    I ~ {\stackrel{\eta \gg 1}{\longrightarrow}} &
\int_0^{\eta}\phi(y)~dy  
+ \frac{\pi^2}{6}\left.\frac{d\phi}{dy}\right|_{y=\eta} 
+ \frac{7\pi^4}{360}\left.\frac{d^3\phi}{dy^3}\right|_{y=\eta} \nonumber \\ 
& + \frac{31\pi^6}{15120} \left.\frac{d^5\phi}{dy^5}\right|_{y=\eta}  + \ldots.  
\end{align} 
The LO and NLO term have previously been determined~\cite{Constantinou2015, Constantinou:2016hvf}; here we fully compute \N2LO for the first time.

\subsection{Thermodynamic properties}
To perform the N$^{2}$LO extension, we first derive the fifth derivative of $\phi(y)$ analytically [see Eq.~\eqref{eq:fifthderivphi} in App.~\ref{app:extensionfull}], then calculate the baryon number density $n(p_\mu)$ through N$^{2}$LO and perturbatively invert the resulting expression to express $p_\mu$ in terms of the fixed zero-temperature Fermi momentum $p_F$. We then substitute this result into the entropy density expression,
\begin{equation}
\begin{aligned}
    \label{eq:entdensn2logeneral}
    s(p) = -\frac{\nu}{2\pi^{2}} \int dp~p^2 &\bigg[f(p) \ln f(p) \\
    &+ [1 - f(p)] \ln [1 - f(p)]\bigg],
\end{aligned}
\end{equation}
where $\nu$ denotes the internal degrees of freedom, and recast it using Maxwell relations to obtain
\begin{align}
    \label{eq:entropydensityusingmu}
    s(p) &= \frac{1}{T} \Bigg\{ \frac{5\nu}{12\pi^2 m} \int p^4 f(p) dp  - n\frac{p_\mu^2}{2m} \nonumber \\ 
    &+ \frac{\nu}{2\pi^2}\int dp~p^2 f(p) \left[ R(p) - R(p_\mu) + \frac{p}{3}\frac{dR(p)}{dp} \right] \Bigg\}.
\end{align}
We use the Sommerfeld expansion and substitute the perturbative expansion for $p_\mu$ in terms of $p_F$, retaining the terms through $\mathcal{O}(T^5)$. The resulting expression for the entropy density at N$^2$LO is then
\begin{align}
    \label{eq:entdensn2lofull}
    s(n_B, T) =~&2 a n_B T - \frac{16}{5\pi^2}a^3 n_B T^3(1-L_F(n_B)) \nonumber \\ 
    &-\frac{7904}{315\pi^4}a^5 n_B T^5 (1 - Z_F(n_B)),
\end{align}
where we have used the definitions of the level density parameter 
\begin{equation}
    a = \frac{\pi^2m^*}{2p_F^2}= \frac{\pi^2}{4T_F},
\end{equation} 
and the baryon number density $n_B$, where the dependence on spin degeneracy has been absorbed. In this expression, $L_F(n_B)$ and $Z_F(n_B)$ are functions of $n_B$ containing multiple higher-order derivatives of $\mathcal{M}(p)$. Their full definitions are provided in Appendix~\ref{app:extensionfull} in Eqs.~\eqref{eq:ellfdef} and~\eqref{eq:zeefdef}.
Having derived the entropy density, we can obtain other thermal properties: thermal energy $E_{th}$, thermal pressure $P_{th}$, thermal chemical potential $\mu_{th}$, the specific heats at constant volume and constant pressure, $C_V$ and $C_P$ respectively, and the thermal index $\Gamma_{th}$. The thermal energy and the thermal pressure are given by 
\begin{equation}
\begin{split}
    E_{th}&(n_B, T) = \int T dS \equiv \int T \left(\frac{dS}{dT}\right) dT \\ 
    &= aT^2 - \frac{12}{5\pi^2}a^3T^4(1-L_F) - \frac{3952}{189\pi^4} a^5 T^6 (1 - Z_F)
\end{split}
\end{equation}
and
\begin{equation}
\begin{split}
    P_{th}(n_B&, T) = -n^2 \int \left(\frac{dS}{dn}\right) dT \\
    = &\frac{2}{3}anQT^2 - \frac{8}{5\pi^2}a^3nQT^4 \Bigg(1-L_F +\frac{n}{2Q}\frac{dL_F}{dn}\Bigg) \\
    &- \frac{7904}{567\pi^4}a^5 n Q T^6 \Bigg(1 - Z_F + \frac{3n}{10Q}\frac{dZ_F}{dn}\Bigg), 
\end{split}
\end{equation}
respectively, where
\begin{equation}
    Q = 1 - \frac{3n}{2m^*}\frac{dm^*}{dn}.
\end{equation}
The thermal chemical potential, specific heats at constant volume and pressure, and the thermal index $\Gamma_{th}$ are obtained using standard thermodynamic expressions~\cite{Landau:1980mil} and are given by
\begin{equation}
\begin{split}
    \mu_{th}(n_B&, T) = - \int \frac{ds}{dn} dT \\ 
    = &-a\left(1-\frac{2Q}{3}\right)T^2 \\ 
    &+ \frac{4}{5\pi^2}a^3T^4\Bigg[(1-L_F)(1-2Q) -n\frac{dL_F}{dn}\Bigg] \\ 
    &+ \frac{3952}{945\pi^4} a^5 T^6\left[(1 - Z_F) \left(1 - \frac{10}{3}Q\right) - n \frac{d Z_F}{dn} \right] \, ,
\end{split}
\end{equation}

\begin{equation}
\begin{aligned}
\label{eq:otherthermoquantitiesn2lo}
    C_V = T\left.\frac{dS}{dT}\right|_n =& \, 2aT- \frac{48}{5\pi^2}a^3T^3(1-L_F) \\
    &- \frac{7904}{63\pi^4} a^5 T^5 (1 - Z_F)\, ,  \\ 
    C_P = T\left.\frac{dS}{dT}\right|_P =& \, C_V +  \frac{T}{n^2} \frac{\left(\left.\frac{\partial P_{th}}{\partial T}\right|_n\right)^2}{\left.\frac{\partial P_{total}}{\partial n}\right|_T} \\
    =& \, C_V + \frac{16}{9}\frac{a^2 Q^2 T^3}{\left(\left.\frac{\partial P}{\partial n}\right)\right|_T} \, , 
\end{aligned}
\end{equation}
and
\begin{equation}
\begin{split}
    \Gamma_{th} =& \, 1+\frac{P_{th}}{nE_{th}} \\
    =& \, 1+\frac{2Q}{3} - \frac{4}{5\pi^2}a^2nT^2\frac{dL_F}{dn}  - \frac{16}{4725\pi^4}a^4 n T^4 \\
    \times&\, \left(567 (1 - L_F) \frac{dL_F}{dn} + 1235 \frac{dZ_F}{dn}\right). 
\end{split}
\end{equation}
We note that the definition for $C_P$ at \N2LO is the same as NLO, since the next nonvanishing contribution beyond NLO not contained in $C_V$ is $\mathcal{O}(T^7)$, but we include it here for completeness.


\section{BUQEYE truncation error for FLT}\label{sec:buqeyeflt}

While truncating the Sommerfeld expansion at a given order yields a straightforward approximation, it does not by itself provide a quantitative estimate of the uncertainty associated with the omitted higher-order terms. Understanding the order-by-order convergence of this series is particularly relevant when extending the expansion beyond LO, where the relative importance of successive terms depends on both the temperature and the density-dependent properties of the underlying quasiparticle spectrum. 

To assess the convergence and predictive accuracy of the expansion, we therefore adopt the BUQEYE truncation error model~\cite{Melendez:2019izc}. The BUQEYE model offers a probabilistic mechanism to account for residual higher-order terms and evaluate overall truncation uncertainty. Although previously applied to estimate truncation errors in both $\chi$EFT~\cite{Drischler:2020yad,Drischler:2020hwi, Millican:2024yuz, Millican:2025sdp} and perturbative QCD~\cite{Semposki:2024vnp, Semposki:2025etb} equations of state, the framework is applicable to a broader class of perturbative expansions with suitable dimensionless parameters. Consequently, this model is naturally suited to quantifying truncation uncertainties in the Sommerfeld expansions of the thermal properties derived above.

\subsection{The BUQEYE truncation error model} \label{sec:buqeyemodelflt}

For an expansion known up to order $k$, an observable $y(x)$ is written in the form
\begin{equation}
    y(x) \approx y_\textrm{ref}(x) \sum_{n=0}^k c_n(x) Q^n(x),
\end{equation}
where $y_\textrm{ref}(x)$ sets the reference scale governed by dimensional analysis or leading-order asymptotics, $Q(x)$ denotes the small dimensionless expansion parameter characterizing the theory's separation of scales and $c_n(x)$ are dimensionless coefficients at each order.

Our goal is to use these lower-order coefficients to model the truncation error introduced by the omitted higher-order terms $(n>k)$. This can be done by leveraging the convergent property of such a series, yielding
\begin{equation}
    \delta y(x) = y_\textrm{ref}(x) \sum_{n=k+1}^\infty c_n(x) Q^n(x),
\end{equation}
where we now may sum to infinite order and thereby obtain the uncertainties to all orders of the series. Since $y_\textrm{ref}(x)$ and $Q^n(x)$ are known, it only remains to determine the unknown higher-order coefficients $c_n(x)$ for $n > k$. We assume these are independent and identically distributed curves drawn from an underlying Gaussian process (GP). 
This prior assumption is justified since the physical scales and momentum dependence are already factorized into $y_\textrm{ref}$ and $Q(x)$, leaving the coefficients $c_n(x)$ as natural, (that is, $\mathcal{O}(1)$), dimensionless functions.\footnote{We note that if after attempting this procedure there is still some structure in the residuals, this indicates a departure from these assumptions. However, the diagnostic tests presented here will help identify model misspecifications.} These coefficients also capture the smoothness properties of the order-by-order corrections to the observable~\cite{Millican:2024yuz}.

The coefficients, in their GP parametrization, are written as
\begin{equation}
    c_n(x) \sim \mathcal{GP}[0, \bar{c}^{2}r(x, x';\ell)],
\end{equation}
with a zero mean and a squared-exponential radial basis function (RBF) kernel, 
\begin{equation}
    \bar{c}^{2} r(x, x'; \ell) = \bar{c}^{2} \exp\bigg[-\frac{(x - x')^{2}}{2\ell^{2}}\bigg].
\end{equation}
The hyperparameters, $\bar{c}$ (marginal variance) and $\ell$ (length scale), are optimized during training using the known coefficients. 
The parameter $\bar{c}$ functions as a control on the magnitude of the coefficients' fluctuations, and $\ell$ is the correlation length of the coefficients. 

The BUQEYE model imposes additional priors on the GP hyperparameters: $\bar{c}^{2}$ possesses a scale normal-inverse-$\chi^2$ distribution with parameters $\nu_0$ and $\tau_0$, controlling the degrees of freedom and spread of the prior, respectively, while $\ell$ is restricted to positive values. Their values are determined from their application to the FLT expansion in the following section. Calibrating these hyperparameters using the known orders determines the coefficient distribution and, consequently, the truncation error of $y(x)$. Typically this is written as~\cite{Melendez:2019izc}
\begin{align}
    \delta y_{k}(x)|\bm{\theta}, Q \sim \mathcal{GP}[0, \bar{c}^{2}R_{\delta k}(x, x';\ell)],
\end{align}
where
\begin{align}
R_{\delta_k}(x,x';\ell) &= y_\textrm{ref}(x) y_\textrm{ref}(x') \frac{[Q(x)Q(x')]^{k+1}}{1 - Q(x)Q(x')}r(x,x';\ell).
\end{align}
Here, we adopt the mean function $m(x) = 0$, which is a standard choice in the absence of a clear motivation for a non-zero mean. The squared-exponential RBF kernel $r$ imposes a strong constraint on the smoothness of the distribution. Although other choices are possible, we restrict our analysis to this kernel and leave exploring more sophisticated kernels to future endeavours. 


\subsection{Application to the FLT expansion} \label{sec:buqeyeappflt}

We now apply the BUQEYE framework to the entropy density, which serves as the basis for calculating several other thermal properties within FLT. We first identify the appropriate reference scale, $y_\textrm{ref}$, and expansion parameter $Q$. As a generic choice, we take the LO contribution as the reference scale,
\begin{align}
    y_\textrm{ref}(x) &\equiv  s^{(\textrm{LO})}(n_B,T) \nonumber \\ &= 2a(n_B)n_B T = \frac{\pi^2 n_B}{2} \left(\frac{T}{T_F}\right).
\end{align}
As the Sommerfeld expansion is an expansion around zero-temperature, degenerate matter, the natural choice for $Q$, given the structure of Eq.~\eqref{eq:entdensn2lofull}, is $Q = (T/T_F)^2$. The absence of odd powers reflects the particle-hole symmetry of the standard Sommerfeld expansion, in which contributions from even derivatives are neglected. Since FLT is formulated in terms of quasiparticle properties rather than the underlying nuclear interaction, no explicit nuclear interaction scale enters the expansion. 

This choice recasts our series into the required geometric form to use the BUQEYE truncation error model. The resulting expansion coefficients are therefore independent of $T$, and are given as
\begin{align}
    c_0(n_B) &= 1 \\
    c_1(n_B) &= -\frac{\pi^2}{10}(1 - L_F(n_B)) \\
    c_2(n_B) &= -\frac{247 \pi^4}{5040} (1 - Z_F(n_B)).
\end{align}
As such, the GP over the coefficients is one-dimensional, with correlations only in $n_B$. We train the RBF kernel using selected points from $c_1(n_B)$ and $c_2(n_B)$, excluding $c_0(n_B)$ since it is a constant across the density range and hence is not indicative of the behaviour of the remaining coefficients. We follow the prescription of Ref.~\cite{Melendez:2019izc}, adopting the scaled inverse-$\chi^2$ prior for the hyperparameters $\ell$ and $\bar{c}^{2}$. We do not adjust the forms of the priors on the variance and lengthscale here, taking them directly from their original specifications in Ref.~\cite{Melendez:2019izc}. 

We use this trained GP kernel $r(n_B, n_B'; \ell)$ to construct the full covariance function of the truncation error, $\bar{c}^2 R_{\delta k}(n_B, n_B', T, T'; \ell)$, which in turn gives a full distribution $\delta y_{k}$~\cite{Melendez:2019izc}:
\begin{align}
    \delta &y_{k}(n_B, T)|\bm{\theta}, Q \sim \mathcal{GP}[0, \bar{c}^{2}R_{\delta k}(n_B, T, n_B', T';\ell)],
\end{align}
with
\begin{equation}
\begin{aligned}
\label{eq:covariancepseudoonedim}
R_{\delta_k}(n_B, &T, n_B', T';\ell) = y_\textrm{ref}(n_B, T) y_\textrm{ref}(n_B', T') \\ &\times \frac{[Q(n_B, T)Q(n_B', T')]^{k+1}}{1 - Q(n_B, T)Q(n_B', T')}r(n_B,n_B';\ell).
\end{aligned}
\end{equation}
The BUQEYE model is applied numerically using the \texttt{gsum} package~\cite{Melendez:2019izc}, suitably modified to accommodate the two-dimensional covariance function $R_{\delta k}$ considered here. 

\subsection{Diagnostics}

After training the GP, we validate it against held-out data from $c_1$ and $c_2$. To rigorously assess the statistical validity of our assumptions, we employ a suite of diagnostics that quantitatively determine if the BUQEYE model performs as expected. In particular, we pick three: the pivoted Cholesky decomposition $\textrm{D}_\textrm{PC}$, the Mahalanobis distance $\textrm{D}^2_{\textrm{MD}}$, and the empirical coverage metric $\textrm{D}_\textrm{CI}$. 

\begin{figure*}[!htp]
    \centering
    \includegraphics[width=\linewidth]{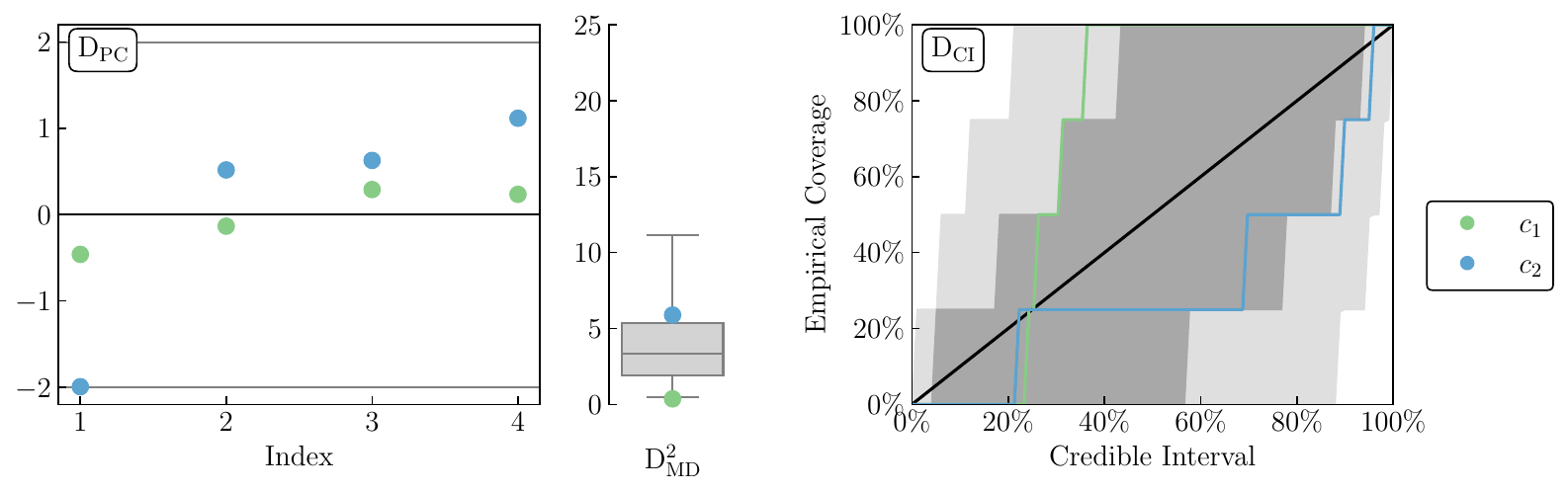}
    \caption{The diagnostic test suite for our GP fits to the coefficients from the FLT expansion for PNM. $\textrm{D}_\textrm{PC}$ refers to the pivoted Cholesky decomposition, $\textrm{D}^2_\textrm{MD}$ the Mahalanobis distance, and $\textrm{D}_\textrm{CI}$ the empirical coverage metric. In this figure we plot each diagnostic for $c_1$ and $c_2$. We  neglect $c_0$ since it was not used in the GP training step. The diagnostics here are calculated with two original training points and four validation points.}
    \label{fig:diagnosticsflt}
\end{figure*}

\emph{Pivoted Cholesky decomposition.} A common way to check a fit is to look at the weighted residuals at each data point; here we do this over a vector of validation points from our coefficient curves. We can write this as
\begin{equation}
    \textrm{D}_{\textrm{PC}} = G^{-1} (\bm{f} - \bm{m}),
\end{equation}
where $\bm{f}$ is the vector of validation points, $\bm{m}$ is the mean from the fitted GP, and $G$ is a standard deviation matrix that we obtain from a pivoted Cholesky decomposition of the covariance matrix $K$ given by $K = GG^T$. 

For a well-calibrated GP, the pivoted Cholesky decomposition should show a random scatter of residuals around zero, with no systematic structure, since we choose $\bm{m} = 0$. Deviations from this behavior can reveal features of the coefficient curves that the GP fails to capture. For numerous examples of these patterns and their interpretations, we refer the interested reader to Ref.~\cite{Millican:2024yuz}.

\emph{Mahalanobis distance.} For an error model with correlated uncertainties, such as the BUQEYE truncation model, we cannot use a scalar metric like $\chi^2$ to measure the so-called goodness of fit; instead, we generalize $\chi^2$ to a correlated theory error and obtain the squared Mahalanobis distance~\cite{Semposki:2022gcp, Millican:2024yuz}
\begin{equation}
    \textrm{D}^2_\textrm{MD} = (\bm{f} - \bm{m})^T K^{-1}(\bm{f} - \bm{m}),
\end{equation}
where $\bm{f}$, $\bm{m}$ and $K$  denote the validation data, GP mean, and covariance, respectively. This diagnostic tests whether $\bm{f}$ is consistent with a multivariate Gaussian distribution with mean $\bm{m}$ and covariance $K$. A successful BUQEYE truncation error model using $V$ validation points will produce a Mahalanobis distance $\textrm{D}_{\textrm{MD}}^2(\bm{f})$ for each coefficient $c_i$ that corresponds to draws from a reference distribution that matches a $\chi_{\nu}^2$ distribution with $\nu = V$ degrees of freedom. 

\emph{Empirical coverage metric.} The empirical coverage\footnote{These are also known as ``weather" plots due to their use in meteorological forecasting~\cite{Millican:2024yuz}.} measures how well the uncertainties of the trained GP's distribution match the uncertainties of the distribution constructed from the validation points. This indicates whether or not the trained GP captures the underlying distribution of the coefficients. The assumed underlying distribution is created by fitting the GP to the training points drawn from the coefficients, and the empirical distribution of the validation points is compared against this distribution. 
Agreement along $y=x$ line indicates that the GP is well calibrated. Curves above this line indicate that the GP variance is too large (underconfidence), while curves below indicate that it is too small (overconfidence). Statistical fluctuations may produce local deviations on either side of the diagonal, so ideal calibration is assessed by the overall agreement rather than pointwise alignment.

\subsection{FLT diagnostics}
\label{sec:fltdiagnostics}

\begin{figure}[!htbp]
    \centering
    \includegraphics[width=\linewidth]{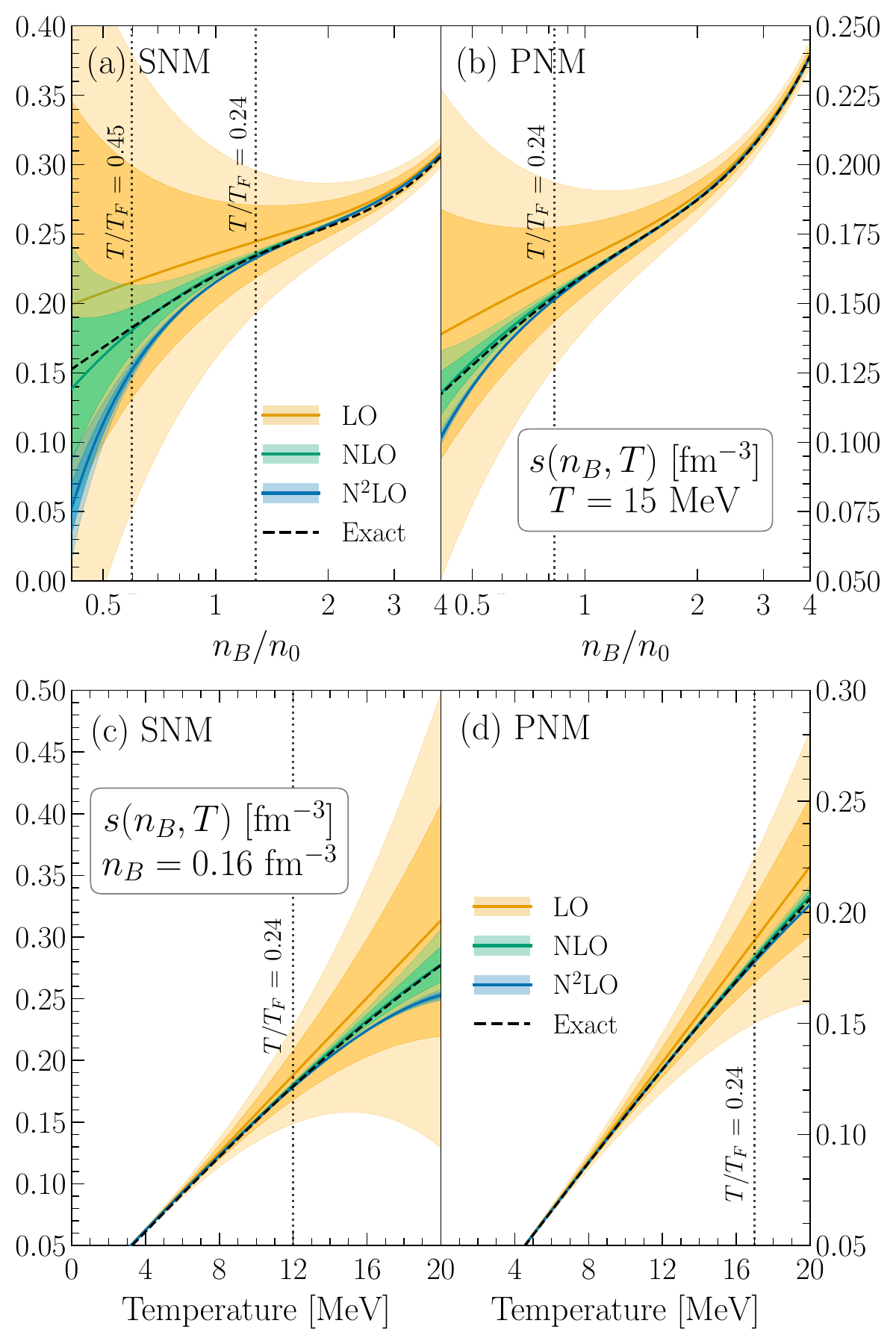}
    \caption{Slices in entropy density $s(n_B, T)$ in SNM and PNM at fixed $T$ [(a) and (b)] and $n_B$ [(c) and (d)] for the FLT expansion through N$^{2}$LO compared with the two-loop result, labelled exact, from Ref.\cite{Zhang2016} at $T = 15$ MeV. Gray dashed lines indicate the breakdown of NLO ($T / T_F \simeq 0.5$) and the breakdown of \N2LO ($T / T_F \simeq 0.24$).}
    \label{fig:entropycuts}
\end{figure}

We first examine the pivoted Cholesky decomposition for the coefficients at NLO and \N2LO in Fig.~\ref{fig:diagnosticsflt} (left panel). Given the limited number of training points, only a few validation points can be selected per coefficient before the covariance matrix becomes singular.
The residuals are predominantly positive, with five (three) lying above (below) zero, and most between $0$ and $1$, suggesting that the coefficients do not fluctuate symmetrically around zero. This behavior is also evident across the full density range and arises from the density dependence of $L_F(n_B)$ and $Z_F(n_B)$ functions, which reflects higher-order derivatives of the effective mass. 

Since the two coefficients do not exhibit an obvious common mean and no alternative, physically motivated reference scale is available, we retain a zero-mean GP. We therefore acknowledge that a single GP may not fully capture the coefficient behavior, potentially leading to an overestimate of the variance relative to that expected if the coefficients were drawn from a common GP. However, this conclusion remains tentative given that only two coefficients are available; additional orders are needed to establish whether this behavior is systematic.

We then turn to the Mahalanobis distance. We compute $\textrm{D}^2_\textrm{MD}$ using the same validation points from the coefficient curves, and show the result in the middle panel of Fig.~\ref{fig:diagnosticsflt}. The NLO result sits at the edge of the lower whisker (corresponding to approximately the lower edge of the 2$\sigma$ region), while the \N2LO point is at the upper edge of the box (75th percentile). This indicates that the \N2LO coefficient reasonably reflects the underlying distribution while the NLO coefficient is a bit lower than desired, and is closer to an outlier range for $\chi^2$ distribution with five degrees of freedom. It is likely, therefore, that GP uncertainties for NLO are slightly too large, consistent with the positive bias observed in the pivoted Cholesky decomposition. 

Finally, the empirical coverage metric is shown in Fig.~\ref{fig:diagnosticsflt} (right-most plot). The coefficient for NLO is above the $y = x$ line over nearly the entire interval range, indicating underconfidence and likely overestimated uncertainties. Conversely, the \N2LO coefficient is predominantly below the diagonal, indicating overconfidence and likely underestimated uncertainties. Taken together, these results indicate that we cannot easily mitigate these issues, as fixing one coefficient would further exacerbate the shortcomings of the other. Hence, the geometric series assumption underlying the use of the BUQEYE truncation error model is not completely satisfied here, and motivates future investigation of amendments to this treatment.

\begin{figure}[ht]
    \centering
    \includegraphics[width=\linewidth]{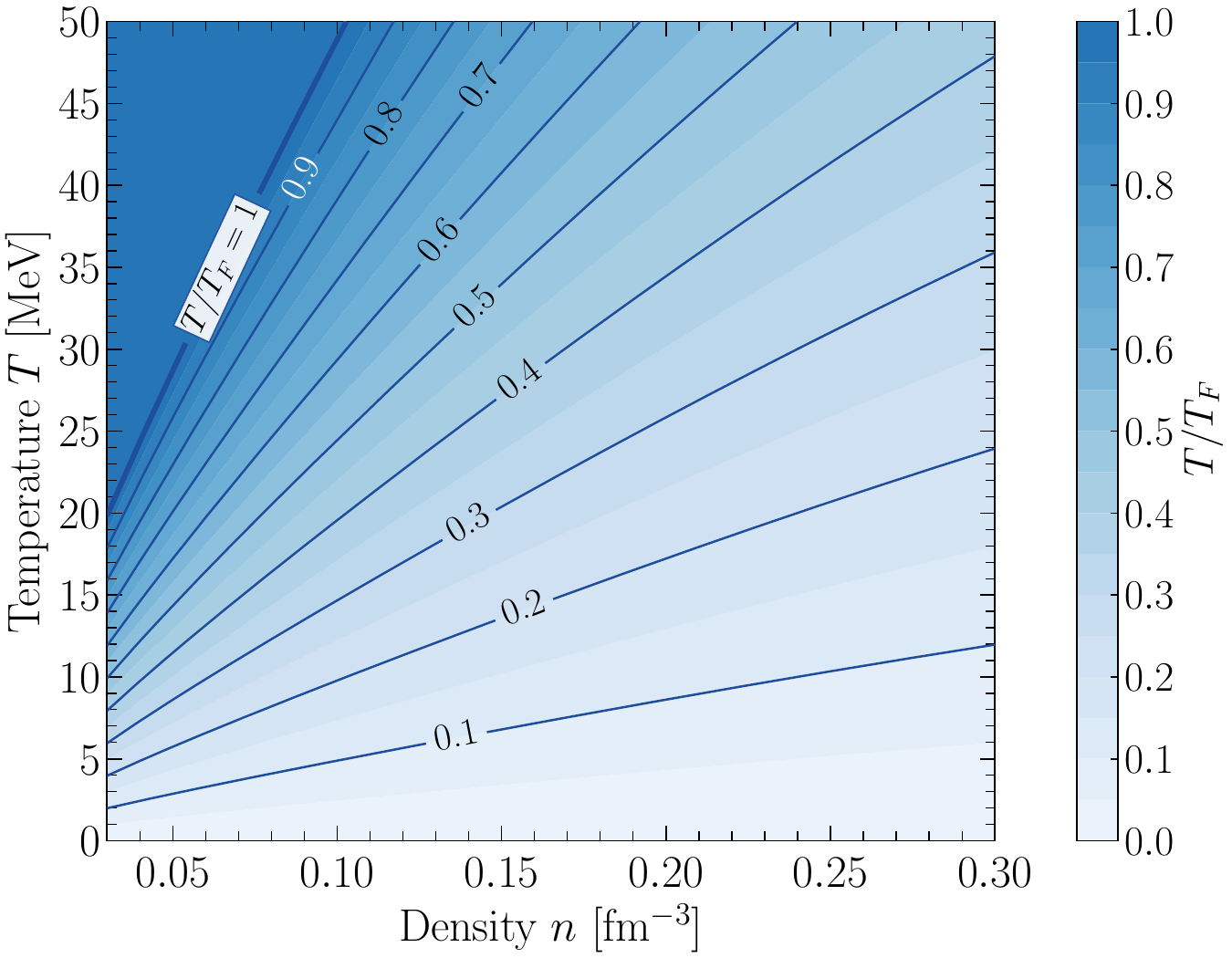}
    \caption{Contour map of the degeneracy condition, $T \ll T_F$ in the $(n, T)$ plane, for the FLT series expansion in PNM. 
    }
    \label{fig:degeneracyplot}
\end{figure}

\subsection{Results} \label{sec:fltresults}

We now examine the truncation of the FLT series for our specific choice of EOS. We exclude densities below $n_B = 0.07 \fm^{-3}$ as matter at these densities is no longer a uniform Fermi liquid. Although we consider temperatures up to $T = 40$ MeV, near the maximum temperature expected to be probed in a BNS merger, the temperature-dependence of the spectrum is no longer negligible at higher temperatures for our choice of EOS~\cite{Constantinou:2016hvf}. Moreover, the FLT series cannot be extended to this temperature without sacrificing the low density region near $0.5 n_0$, where the BUQEYE model becomes infinite, therefore we restrict the analysis to $T = 20$ MeV.

\begin{figure}
    \centering
    \includegraphics[width=\columnwidth]{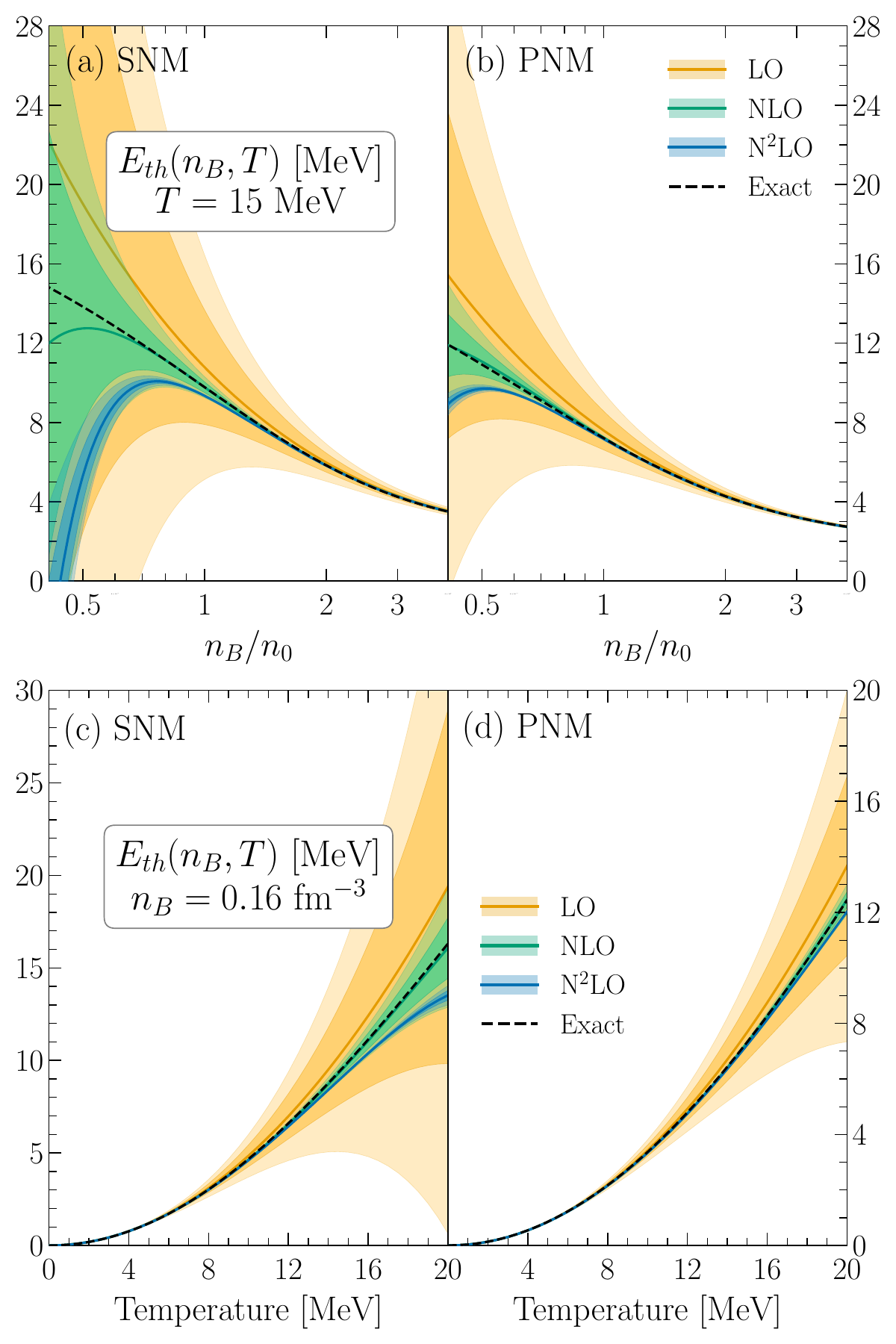}
    \caption{The thermal energy $E_{th}(n_B, T)$ from the FLT series up to \N2LO compared with the exact  results for the same quantity.}
    \label{fig:cut_temp_energy}
\end{figure}

Figure~\ref{fig:entropycuts} shows error bands for entropy density $s(n_B, T)$ at LO, NLO, and \N2LO as slices at $T = 15$ MeV and $n_B = 0.16$ fm$^{-3}$, for pure neutron matter (PNM) and symmetric nuclear matter (SNM). Figure~\ref{fig:cut_temp_energy} shows the same bands for the thermal energy. We compare these calculations to two-loop calculations, labelled exact, at 15 MeV from Ref.~\cite{Zhang2016}. At high densities, the NLO and \N2LO means closely follow the exact curve. At lower densities, however, the mean deviation of the \N2LO result grows more rapidly than that of NLO, starting around $T/T_F \approx 0.24$, as indicated by the dotted grey line.\footnote{Fig.~\ref{fig:entropycuts}(a) includes a spinodally unstable region for nuclear matter at this temperature, accounting for the offset between the two-loop entropy density and the order-by-order FLT results (see Ref.~\cite{Lalit:2018dps} for further discussion of spinodal regions).} 
At this point, the BUQEYE truncation error expansion parameter is $Q = (T / T_F)^2 \approx 0.06$ for which the truncation uncertainties of the FLT expansion ought to still be well-described by the BUQEYE model.

Since we know the EOS we are comparing to is, in fact, a Fermi liquid, the breakdown of FLT must arise from the approximations used in evaluating the Sommerfeld coefficients, including contributions from unphysical negative-energy states. However, at $T/T_F \simeq 0.24$ this error is expected to only be about $0.3\%$, far less than we see. The apparent breakdown in FLT is not, in fact, driven by the loss of degeneracy, but rather by the failure of the approximately geometric scaling assumed by the BUQEYE model. In fact, terms in the Sommerfeld expansion scale roughly as $Q^k (2k + 1)!/8^k$, up to an order unity constant and at $T/T_F = 0.24$, the ratio between \N2LO and NLO is expected to be about $0.3$, a more reasonable value for breakdown than $Q \approx 0.06$. This factorial growth reflects the asymptotic nature of the Sommerfeld expansion and helps explain why NLO can remain accurate even when the higher-order series appears to break down. Evidently the FLT series in its standard formulation is only valid at \N2LO up to $T/T_F \simeq 0.24$.  

Figure~\ref{fig:degeneracyplot} shows the degeneracy condition across the full range of $(n_B, T)$ considered in this study. The breakdown begins at lower temperatures at low density ($T \simeq 15 \MeV$ at $n_B = 0.1 \fm^{-3}$) and shifts to higher temperatures at higher densities ($T \simeq 35 \MeV$ at $n_B = 0.32 \fm^{-3}$). Similar constraints for NLO were noted in Ref.~\cite{Constantinou:2016hvf}. Unfortunately, these higher temperatures are of greatest phenomenological interest for BNS mergers (and to a lesser extent CCSNe). We therefore seek to extend the \N2LO FLT description to higher temperatures and lower densities, covering the full neutron star core. Doing so requires a better understanding of the divergence and, if possible, a means of controlling it where the quasiparticle description remains valid. 

\section{The Borel summation of FLT}\label{sec:borelflt}

The Sommerfeld expansion is generally asymptotic (see Ref.~\cite{yj83-j9p1} for an explicit derivation of under what conditions it converges absolutely). This behaviour is also evident from a direct evaluation of the expansion coefficients: for polynomial or exponential integrands, the coefficients grow approximately as $(2k + 1)!/8^k$, up to factors that are polynomial in $k$ for a term with $2k-1$ derivatives. Consequently, at order $k$ (\N2LO: k = 2) the series stops improving once $T_F^2 / T^2 \simeq (k^2+k)/2$. Beyond this order, including more terms makes the approximation worse.

Applying the BUQEYE truncation model with confidence requires access to enough higher-order terms beyond the truncation point in temperature to confirm the expected geometric scaling of the expansion coefficients. At minimum, two or three additional orders are desirable for this purpose. Here we have computed terms only through $k=2$ (highest power $T^{2k+1} = T^5$), which limits this check. For the temperatures relevant to CCSNe and BNS mergers, which can reach several tens of MeV, the asymptotic behavior of the Sommerfeld expansion becomes a significant concern. For PNM at nuclear density, the expansion has entered the regime of monotonically increasing terms by approximately N$^8$LO at $T = 10$ MeV. At $T = 20$ MeV this occurs already around N$^4$LO. 

These estimates should be regarded as upper bounds on the usable order; the expansion can become poorly behaved several orders earlier, before the terms increase strictly monotonically. Consequently, controlling the truncation behavior of the Sommerfeld expansion is essential for the UQ developed here and becomes increasingly important for future calculations that may attempt to extend the expansion to higher orders.  

\subsection{Borel Resummation} \label{sec:borelformalism}

For an asymptotic series whose coefficients exhibit factorial growth,
\begin{equation}
\label{eq:normseries}
    f(t) = y_{\rm ref} \sum_{n=0}^\infty c_n t^n = y_{\rm ref} \sum_{n=0}^\infty n! \alpha_n t^n
\end{equation}
with $\alpha_n \sim \mathcal{O}(1)$ and $t$ a dimensionless expansion parameter [in our case $T / T_F$ since the terms in the normal Sommerfeld expansion scale as (2n+1)!], Borel resummation provides a standard means of assigning a well-behaved sum to the divergent series. In the standard Borel-resummation framework, the Borel transform of the series in Eq.~\eqref{eq:normseries} is given by~\cite{ASENS_1899_3_16__9_0}
\begin{equation}
    F(s) = y_{\rm ref} \sum_{n=0}^\infty \alpha_n s^n.
\end{equation}
The original series is then recovered through the inverse Borel transform,
\begin{equation}
\label{eq:boreltransform}
    f(t) = \int_0^\infty F(ts) e^{-s} \dd s.
\end{equation}

\begin{figure*}[ht]
    \centering
    \includegraphics[width=\linewidth]{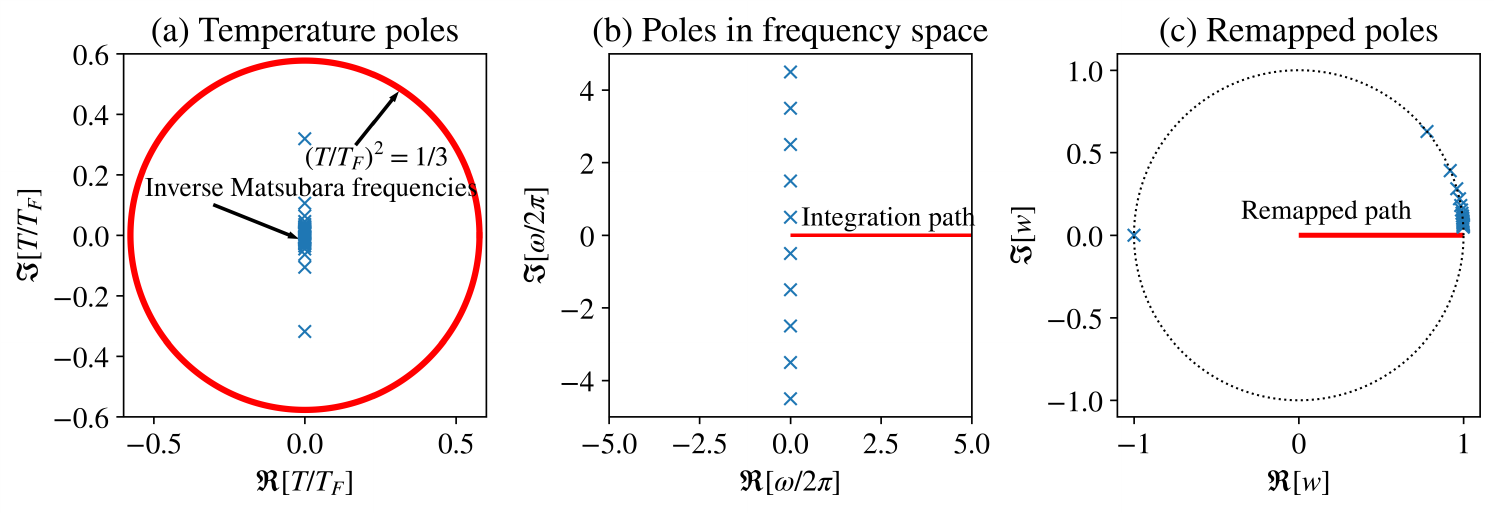}
    \caption{Pole structure of the Fermi-Dirac distribution in temperature space (left), frequency space (center), and frequency space after conformal remapping (right). Note that the left panel is shown for $E=0$. As $E \rightarrow \varepsilon_F$, all the poles bunch up near the origin. See Sec.~\ref{sec:borelformalism} for details.}
    \label{fig:poles}
\end{figure*}
The power of this method becomes apparent from the pole structure of the Fermi-Dirac distribution. In the complex frequency plane, its poles are simply the odd-integer Matsubara frequencies leaving an analytic region around the origin. In the complex temperature plane, however, the poles occur at the \textit{inverse} Matsubara frequencies and with infinitely many accumulating at the origin. This accumulation limits  the applicability of other standard methods like the Pad\'e approximant to improve the convergence of this series. The pole structure for a zero energy state is illustrated in the left panel of Fig.~\ref{fig:poles}.  We choose zero energy for clarity; as the energy approaches Fermi energy, the poles will come closer to the origin and coalesce there in the limit $E \rightarrow \varepsilon_F$. The integral in Eq.~\eqref{eq:boreltransform}, which is a modified Laplace transform, maps the series back to the complex frequency plane, naturally improving its convergence properties. It is straightforward to show that for 
\begin{equation}
    f(t) = \frac{1}{e^{1/t} + 1}
\end{equation}
that $F(s)$ is the inverse Laplace transform of $[\exp (s) + 1]^{-1}$, remapping the poles back to the frequency plane (cf. the center panel of Fig.~\ref{fig:poles}), and restoring an analytic neighborhood around the origin. One might protest that this transformation effectively integrates over states far from the Fermi surface, where FLT is invalid. This is, however, a purely mathematical relation and encodes only properties at the Fermi surface so long as the functions that are integrated remain analytic.

While Borel resummation is a useful method when the analytic form of the series is known, it does not change the power counting of the series. The true benefit comes from working in frequency space where the origin is not a pathological point to expand around. To exploit this, we conformally remap the frequency plane to move the poles outside the neighborhood of the origin where the integration is performed, and expand in powers of the remapped variable. Since the first pole in frequency is at $\pm i \pi$, we perform a conformal remapping given by~\cite{FisherComplex}
\begin{equation}
\label{eq:remap}
    w(s) = \frac{\sqrt{s^2 + \pi^2} - \pi}{\sqrt{s^2 + \pi^2} + \pi} \, .
\end{equation}
The resulting pole structure is shown in the right panel of Fig.~\ref{fig:poles}. Replacing $\pi$ with a smaller positive real number could further reduce the asymptotic behavior, but would make the series less perturbative in $w$ and less geometric as it would more heavily weight portions of the parameter space with $w \simeq 1$, limiting the applicability of the BUQEYE truncation model. Conversely, choosing a larger value would map some poles onto the negative real axis within the neighborhood of the origin,  making the asymptotic behavior more prominent. We therefore use the definition of $w$ given in Eq.~\eqref{eq:remap} as a well-motivated compromise, while recognizing that other values could be explored. 

The resummed series can now be written as 
\begin{equation}
    f(t) = \int_0^1 \exp \bigg[- \frac{2\pi \sqrt{w}}{1-w} \bigg]  \frac{\dd s}{\dd w} F\bigg( \frac{2\pi t \sqrt{w}}{1-w} \bigg) \dd w \, .
\end{equation}
Expanding the integrand in powers of $w$ gives 
\begin{equation}
\begin{split}
\label{eq:borelseriesanal}
    f(t) = &\int_0^1 dw \exp \bigg[- \frac{2\pi \sqrt{w}}{1-w} \bigg] \frac{\pi}{\sqrt{w}} \bigg[ c_0 + 2 \pi c_1 t w^{1/2} \\
    &+ (3 c_0 + 2 \pi^2 c_2 t^2) w + \bigg( 8\pi c_1 t + \frac{4}{3} c_3 \pi^3 t^3 \bigg) w^{3/2} \\
    &+ \bigg(5 c_0 + 10 \pi^2 c_2 t^2 + \frac{2}{3} \pi^4 c_4 t^4 \bigg)w^2 + ... \bigg]
\end{split}
\end{equation}
Performing the integral numerically and discarding odd powers yields the first three terms:
\begin{equation}
\label{eq:borelorders}
\begin{split}
    f(t) = ~&0.906 c_0 + (0.076c_0 + 0.501 c_2 t^2) + (0.013 c_0 \\
    &+ 0.257 c_2 t^2 + 0.169 c_4 t^4) + \mathcal{O}(w^3) \, .
\end{split}
\end{equation}
Equation~\eqref{eq:borelseriesanal} is formally equivalent to the original series, irrespective of how $t$-dependence is mixed between terms. Although polylogarithmic corrections to the Sommerfeld expansion contained in $\calT_n$ make the $c_i$ themselves $t$-dependent, these corrections are subleading for odd powers of $t$ and do not qualitatively alter their scaling. For terms with even powers of $t$, we instead incorporate these corrections into the next order as temperature-dependent contributions (i.e. $c_2 \rightarrow c_2 + c_1 / t$ and $c_4 \rightarrow c_4 + c_3 / t$). This compensates for the additional suppression present in these terms due to weak particle-hole asymmetry. Using coefficients for $c_1$ and $c_3$ based on numerical integration of Eq.~\eqref{eq:borelseriesanal} would slow convergence as it would weight $c_1$ and $c_3$ as if they were order unity.
Coefficients with additional precision through N$^5$LO are given in App.~\ref{app:coeffs}. Summed to all orders, the resummed series is identical to the original series, allowing us to perform a truncation analysis on the resummed series. 

The Borel resummation introduces a slightly more complicated order-by-order convergence. In addition to terms that shrink as powers of $t^2$, convergence now depends on the numerical integral over $w$, resulting in  multiple overlapping radii of convergence. In the limit $T \rightarrow 0$, requiring each successive term to decrease by at least a factor of three, the series ceases to be well-conditioned at the twelfth term (twenty-second power of temperature). For $T^2 / T_F^2 \lesssim 0.1$, the standard FLT expansion is generally preferable at N$^{3}$LO or lower, whereas for $T^2 / T_F^2 \gtrsim 0.2$ Borel resummation becomes necessary at \N2LO or higher to maintain control over at least the next two terms in the series. 

As a result, there is a small region where NLO is preferable to either \N2LO or the Borel resummed series. Figure~\ref{fig:degenerr} identifies the appropriate method across $T/T_F$  and the associated fractional error arising solely from the inability of the canonical Sommerfeld coefficients to reproduce the exact integral, which requires the full $\calT_n$. These corrections are non-negligible for Borel resummation and, to a lesser extent, the standard NLO series, but remain small for \N2LO FLT.

\subsection{Convergence of the Borel series}

One challenge presented by the Borel resummed series for UQ is that the expansion parameter is no longer an explicit function of the parameters of the problem. In order to study the convergence of this series, we express the dominant even coefficients of this series before integration in a closed form:
\begin{equation}
\label{eq:borelterms}
\begin{split}
    f(t) = &\int_0^1 dw \exp \bigg[- \frac{2\pi \sqrt{w}}{1-w} \bigg] \frac{\pi}{\sqrt{w}} \sum_{n =0}^\infty \sum_{m = 0}^n c_{2m} t^{2m} w^n \\
    &\times \frac{(2\pi)^{2m}}{2m!} \bigg[ \chse{m+n+1}{2m+1} + \chse{m+n}{2m+1} \bigg].
\end{split}
\end{equation}
The convergence of this series can be studied by considering ratios of consecutive terms in Eq.~\eqref{eq:borelterms}. Defining 
\begin{equation}
    \label{eq:numint}
    \mathcal{W}_n = \int_0^1 dw \exp \bigg[- \frac{2\pi \sqrt{w}}{1-w} \bigg] \frac{\pi}{\sqrt{w}} w^n \, ,
\end{equation}
the ratio of terms with equal $m$ and consecutive $n$ is
\begin{equation}
\label{eq:equalm}
    \frac{\mathcal{W}_{n+1}}{\mathcal{W}_n} \frac{n + m + 1}{n-m+1} \frac{2n+3}{2n+1}
\end{equation}
while for maximal $m$ and consecutive $n$ it becomes
\begin{equation}
    \frac{\mathcal{W}_{n+1}}{\mathcal{W}_n} \frac{\pi^2}{2} t^2
\end{equation}
assuming the expected $(2m + 1)!/8^m$ scaling of the terms in the Sommerfeld expansion. These relations motivate an effective expansion parameter
\begin{equation}
    \tau =  \frac{\mathcal{W}_{n+1}}{\mathcal{W}_n} \max \bigg[ 1, \frac{\pi^2}{2} t^2 \bigg] \approx \frac{\mathcal{W}_{n+1}}{\mathcal{W}_n} \bigg( 1 + \frac{\pi^2}{2} t^2 \bigg)
\end{equation}
where factors approaching unity in the limit of large $n$ are neglected and the two radii of convergence are summed to avoid kinks that create difficulties for the GP. Although $\mathcal{W}_n$ decreases monotonically, $\mathcal{W}_{n+1}/\mathcal{W}_n\to 1$ at large $n$, reflecting the persistence of the asymptotic character of the original series despite Borel resummation. Thus, for $T \ll T_F \sqrt{2}/\pi$, the original series converges better and Borel summation is unnecessary. 

\begin{figure*}
    \centering
    \includegraphics[width=\linewidth]{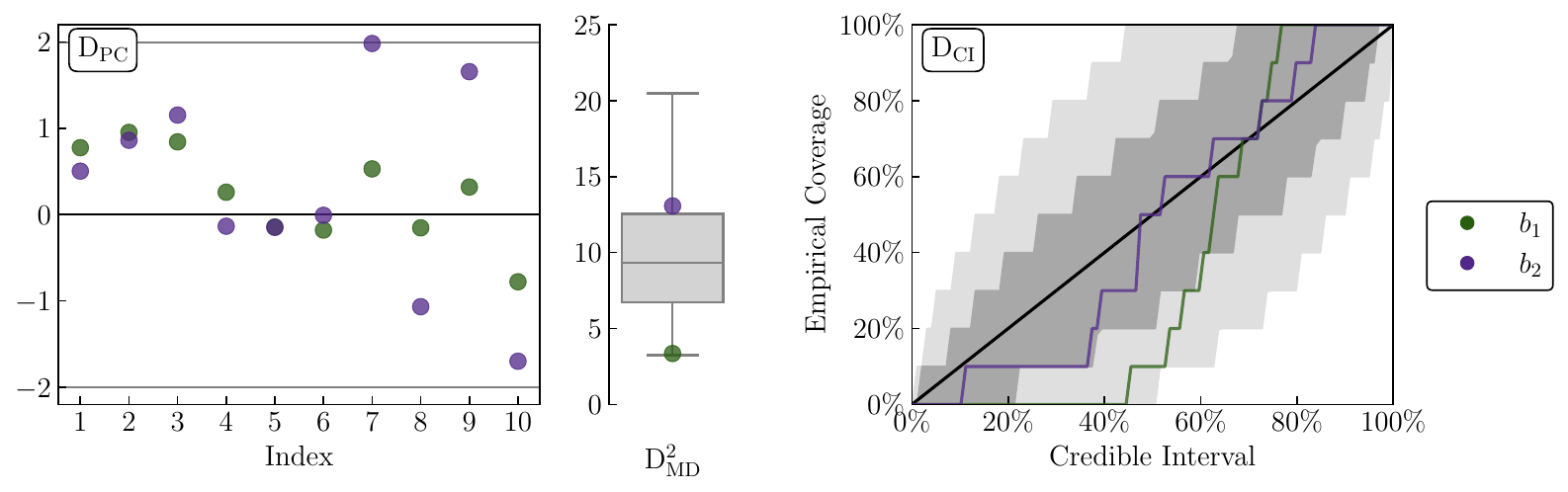}
    \caption{The GP diagnostics for the Borel series in PNM, as in Fig.~\ref{fig:diagnosticsflt}. Using the Borel resummation produces a better spread in the pivoted Cholesky diagnostic (left panel) with respect to the $b_2$ coefficient, implying that the lengthscales determined in our 2D GP optimization are closer to the underlying truth, though we still see a conservative estimate for NLO (see text for full details).}
    \label{fig:borel_diagnostics}
\end{figure*}

For large temperatures where the zero temperature convergence of the Borel series is subdominant, the effects of $\mathcal{W}_n$ on the convergence appear as logarithmic corrections and can be approximated by a power law to determine $\tau$. This sets a lower bound for $\tau$, which should be interpreted as an order of magnitude estimate rather than a true expansion parameter, since the $\mathcal{W}_n$ are not geometric at large $n$. Physically, this regime corresponds to temperatures where the Borel transform offers no benefit and, in fact, results in worse convergence. Since we only consider corrections through $n=2$, we fit $\tau$ up to $n_{\rm max} = 2$, 5, and 10, yielding the following effective expansion parameters:
\begin{equation}
\label{eq:fitting}
    \begin{split}
        n_{\rm max} = 2 &: \tau = 0.054 + 0.264 t^2 \\
        n_{\rm max} = 5 &: \tau = 0.133 + 0.657 t^2 \\
        n_{\rm max} = 10 &: \tau = 0.238 + 1.177 t^2.
    \end{split}
\end{equation}
We adopt $n_{\rm max} = 5$ as our benchmark. The choice $n_{\rm max} = 10$ would be directly useful only if one were to calculate substantially higher orders in the Sommerfeld expansion and wanted exquisitely precise results at very low temperatures.
Our choice of $n_{\rm max}$ balances broader applicability across density and temperature while retaining a few orders past the last calculated order to establish confidence in the scaling of future terms.

Although the new coefficients are temperature-dependent, this does not imply correlations with the expansion parameter. Equation~\eqref{eq:borelseriesanal} shows $w$ and $t$ are formally independent. The temperature-dependence of $\tau$ only appears after fixing the arbitrary cutoff $n_{\rm max}$. Alternatively, at fixed $T^2/T_F^2$, varying $n_{\rm max}$ yields discrete values of $\tau$ spanning zero to infinity. Thus, for the purposes of UQ, the expansion parameter and series coefficients can be treated as statistically independent. 

\begin{figure}[htbp!]
    \centering
    \includegraphics[width=\linewidth]{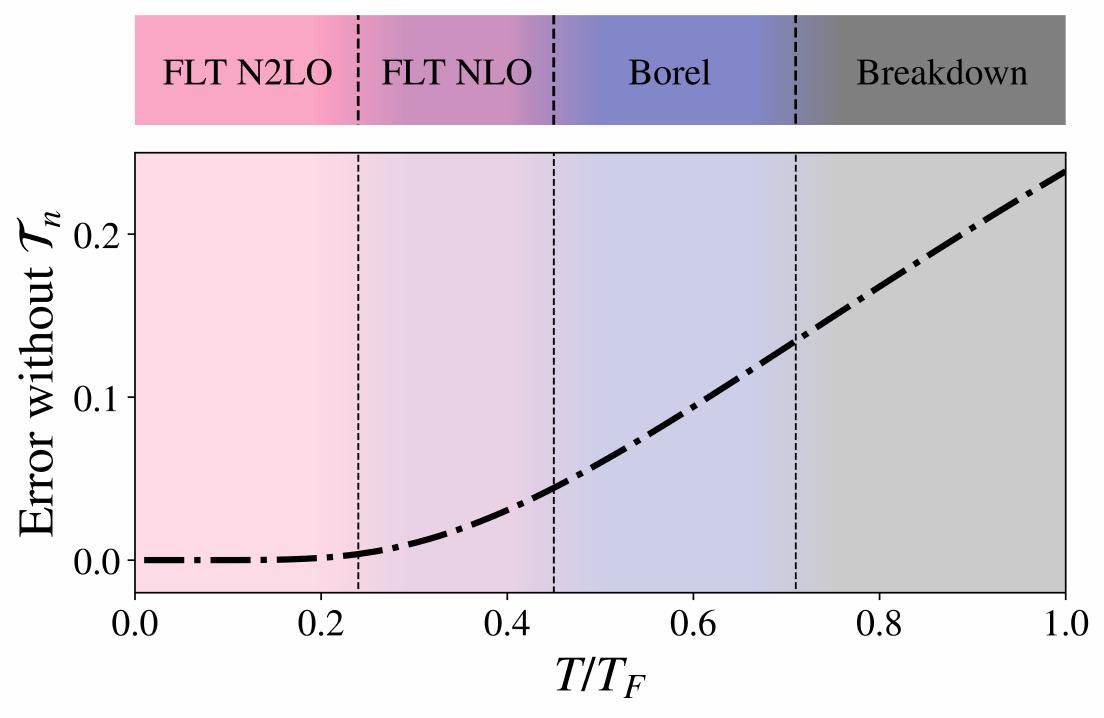}
    \caption{Expected fractional error of the Sommerfeld expansion by omitting $\calT_n$, compared with the range of $T/T_F$ where each method discussed in this paper should be used.}
    \label{fig:degenerr}
\end{figure}

\begin{figure}[!htbp]
    \centering
    \includegraphics[width=\linewidth]{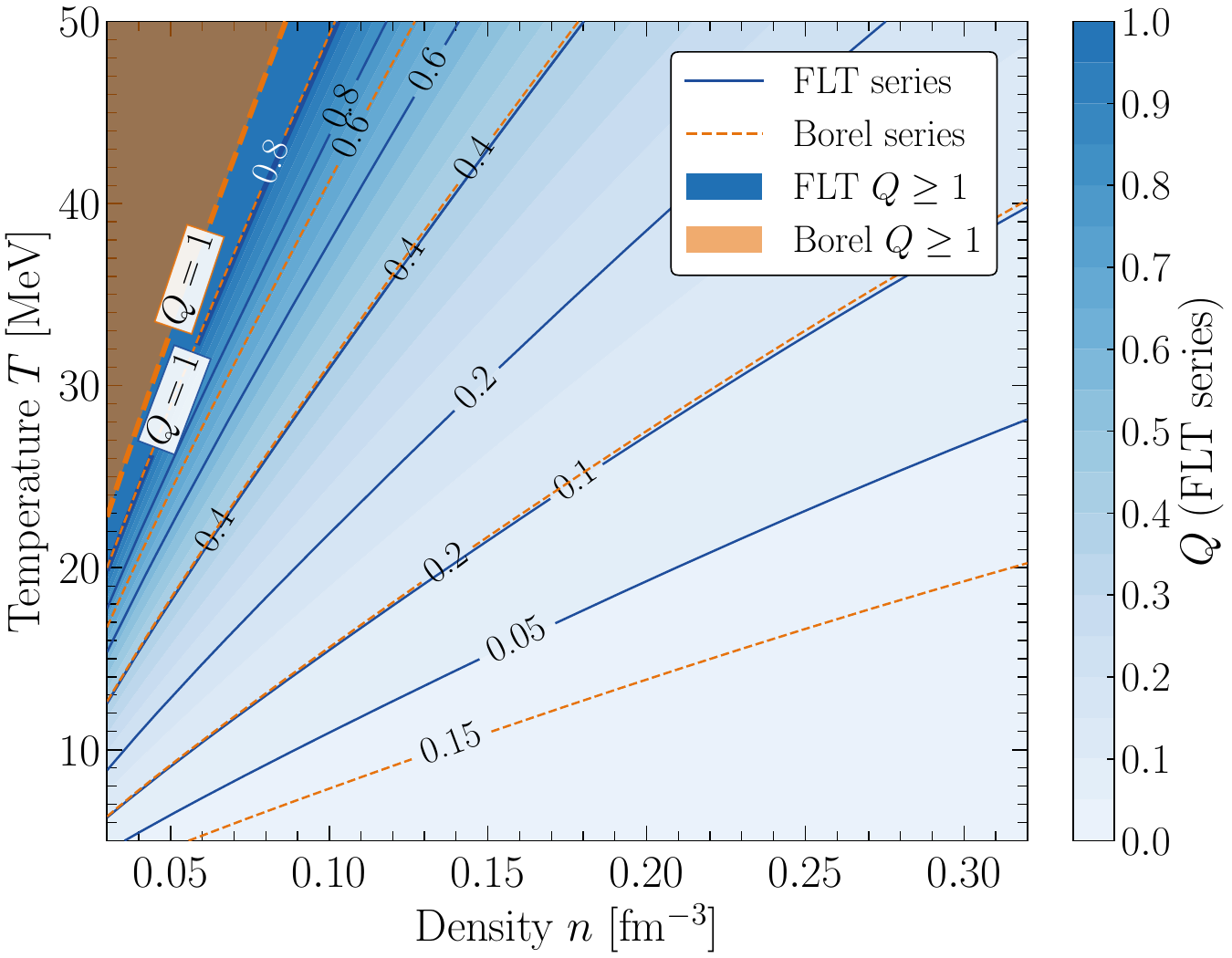}
    \caption{Contours corresponding to the breakdown of the BUQEYE truncation error model  in $(n, T)$ in terms of the expansion parameter $Q$ in PNM for both the FLT and the Borel series. Here $n$ indicates the number density. The dark blue region yields $Q \geq 1$ for the FLT series, whereas the dark orange region corresponds to $Q \geq 1$ for the Borel series. $Q = 1$ is given by the dark blue solid and dark orange dashed lines, respectively.}
    \label{fig:contourplots}
\end{figure}

Figure~\ref{fig:contourplots} highlights the differences between the BUQEYE expansion parameters of the Borel-resummed and the conventional FLT series across $n_B$ and $T$. At $Q \simeq 0.4$, the two series exhibit comparable convergence, where finite temperature scaling dominates the zero temperature behavior.
These regions are illustrated in Fig.~\ref{fig:degenerr}. It should be emphasized that the Borel resummation method does extend the validity of the Sommerfeld expansion to $T/T_F \simeq 1$; rather, it restores approximately geometric convergence, enabling more reliable UQ at higher temperatures. 

\subsection{Applying the BUQEYE model to the Borel FLT resummation}

We first define the reference scale and expansion parameter of the Borel series for the entropy density with $n_\textrm{max} = 5$ to be 
\begin{align}
    y_\textrm{ref}(n_B, T) &= \frac{\pi^2 n_B}{2}\frac{T}{T_F}\\
    Q(n_B, T) &\equiv \tau = 0.133 + 0.657 \left(\frac{T}{T_F}\right)^2.
\end{align}
Hence, the new coefficients $b_i$ to be used in the BUQEYE truncation analysis are determined to be 
\begin{align}
    &b_0 = 0.906 c_0 \\
    \begin{split}
    &b_1 = Q^{-1} \Bigg[ 0.076 c_0 + 0.501 c_1 \bigg( \frac{T}{T_F} \bigg) \\
    &\qquad + 0.501 c_2 \left(\frac{T}{T_F}\right)^2\Bigg] 
    \end{split}
    \\
    \begin{split}
    &b_2 = Q^{-2} \Bigg[ 0.013 c_0 + 0.257 c_1 \frac{T}{T_F} + 0.257 c_2 \left(\frac{T}{T_F}\right)^2 \\
    & \qquad +0.169 c_3 \bigg( \frac{T}{T_F} \bigg)^3+ 0.169 c_4 \left(\frac{T}{T_F}\right)^4 \Bigg], 
    \end{split}
\end{align}
where $c_0, c_2, c_4$ refer to the original coefficients in the FLT expansion, labelled as $c_0, c_1, c_2$ in Sec.~\ref{sec:buqeyeflt}, but now with the additional even powers contributing to NLO and \N2LO (see Sec.~\ref{sec:fltessentials}). We apply the same BUQEYE truncation error model to the results for the Borel resummed series derived above. Resumming the series for entropy density requires a two-dimensional (2D) GP over the coefficient surfaces, making the choice of a kernel that captures correlations in both $n_B$ and $T$ essential. This is also advantageous as the errors incurred by the Sommerfeld approximation become relevant at the temperatures where Borel resummation is applied (see Fig.~\ref{fig:degenerr}). 

To accommodate the temperature-dependent coefficients, we replace the one-dimensional GP kernel in Eq.~\eqref{eq:covariancepseudoonedim} with an anisotropic squared-exponential RBF kernel,
\begin{equation}
    r(\bm{x}, \bm{x}'; \bm{L}) = \exp(-\frac{1}{2}(\bm{x} - \bm{x}')^T \bm{L}^{-1} (\bm{x} - \bm{x}')),
\end{equation}
where $\bm{x} = (n_B, T)$ and
\begin{equation}
\bm{L} = \begin{pmatrix}
       \ell_{n_B}^{-2} & 0 \\
        0 & \ell_{T}^{-2}
    \end{pmatrix},
\end{equation}
containing the independent density and temperature length scales. This type of kernel has been used in  the BUQEYE truncation error analyses of scattering observables~\cite{Millican:2024yuz, Millican:2025sdp}, and for capturing correlations across density and proton fraction in nuclear matter~\cite{Gottling:2025ohe, Lee:2026pci}. This kernel prevents correlations between density and temperature from manifesting in the GP, which are not considered here.

Applying this formalism to the Borel series, we discovered that a linear density input does not adequately capture the coefficient structure across $n_B$. We therefore introduce a nonlinear warping in the form of a logarithmic transformation,
\begin{equation}
    b_n(x_{n_B}, x_{T}) \rightarrow b_n(\log{(x_{n_B})}, x_T).
\end{equation}
This provides a simple way of implementing non-stationarity into the GP~\cite{Millican:2025sdp}. More sophisticated non-stationary kernels and input space warping are left for future studies.

We follow the same procedure as in Sec.~\ref{sec:buqeyeappflt}: train the GP on the two coefficients at NLO and \N2LO and validate it using held-out points. Figure~\ref{fig:borel_diagnostics} shows the resulting diagnostics, now evaluated with substantially more training and validation points, thanks to the less singular kernel. The pivoted Cholesky decomposition residuals (left panel) are well-distributed around zero, indicating that the trained 2D GP captures the coefficient correlations with  a reasonable lengthscale and marginal variance. However, the absence of NLO residuals near the edges of the 2$\sigma$ band suggests a conservative uncertainty, while the increasing spread of the \N2LO residuals across the validation points may indicate overconfidence. The Mahalanobis distance supports this interpretation: the \N2LO result lies near the upper edge of the reference distribution's box, showing no clear evidence of poor calibration, whereas the NLO result lies at the lower whisker. This further suggests a slight overestimate of the NLO marginal variance, consistent with the behavior observed for the original FLT series in Sec~\ref{sec:fltdiagnostics}. 

The empirical coverage shows that both coefficients exhibit overconfidence below $\approx 50\%$, though \N2LO curve follows the diagonal up to $\approx 80\%$, while NLO jumps to being underconfident around $70\%$. This reinforces our conclusion that the NLO uncertainty band is slightly too wide at the credible interval levels considered here, suggesting a modest overestimate of the GP marginal variance. With only two coefficients, however, we cannot rule out the possibility that including higher orders would improve the statistical consistency of the model. Additionally, the \N2LO coefficient exhibits greater structure across the density axis than NLO possesses, hence obtaining a perfectly calibrated GP for both coefficients is difficult, and some amount of compromise is not only expected but inevitable. We see similar behaviour when examining the diagnostics for SNM, therefore we do not include them here.

\subsection{Results}

\begin{figure}[!ht]
    \centering
    \includegraphics[width=\linewidth]{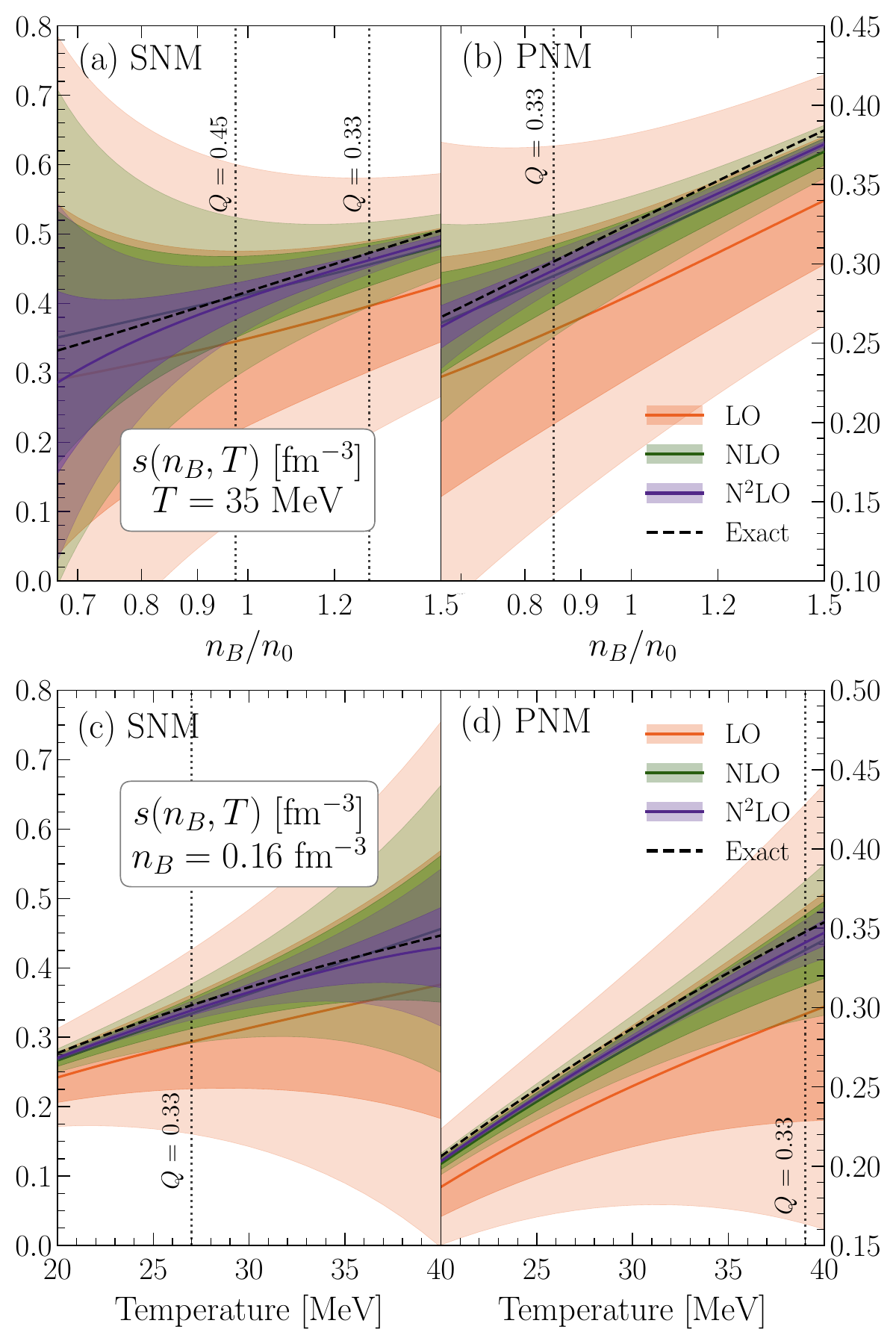}
    \caption{Entropy density $s(n_B, T)$ through \N2LO in the Borel series. [(a), (c)]: SNM calculations at slices in $T = 35$ MeV and $n_B = 0.16$ fm$^{-3}$, respectively. The Borel result is close to the exact result (dashed black line) at high and especially lower densities in SNM, due to the addition of polylogarithmic corrections. [(b), (d)]: PNM calculations at the same temperature and density slices as in SNM.}
    \label{fig:entropy_cuts_borel}
\end{figure}

\begin{figure}
    \centering
    \includegraphics[width=\linewidth]{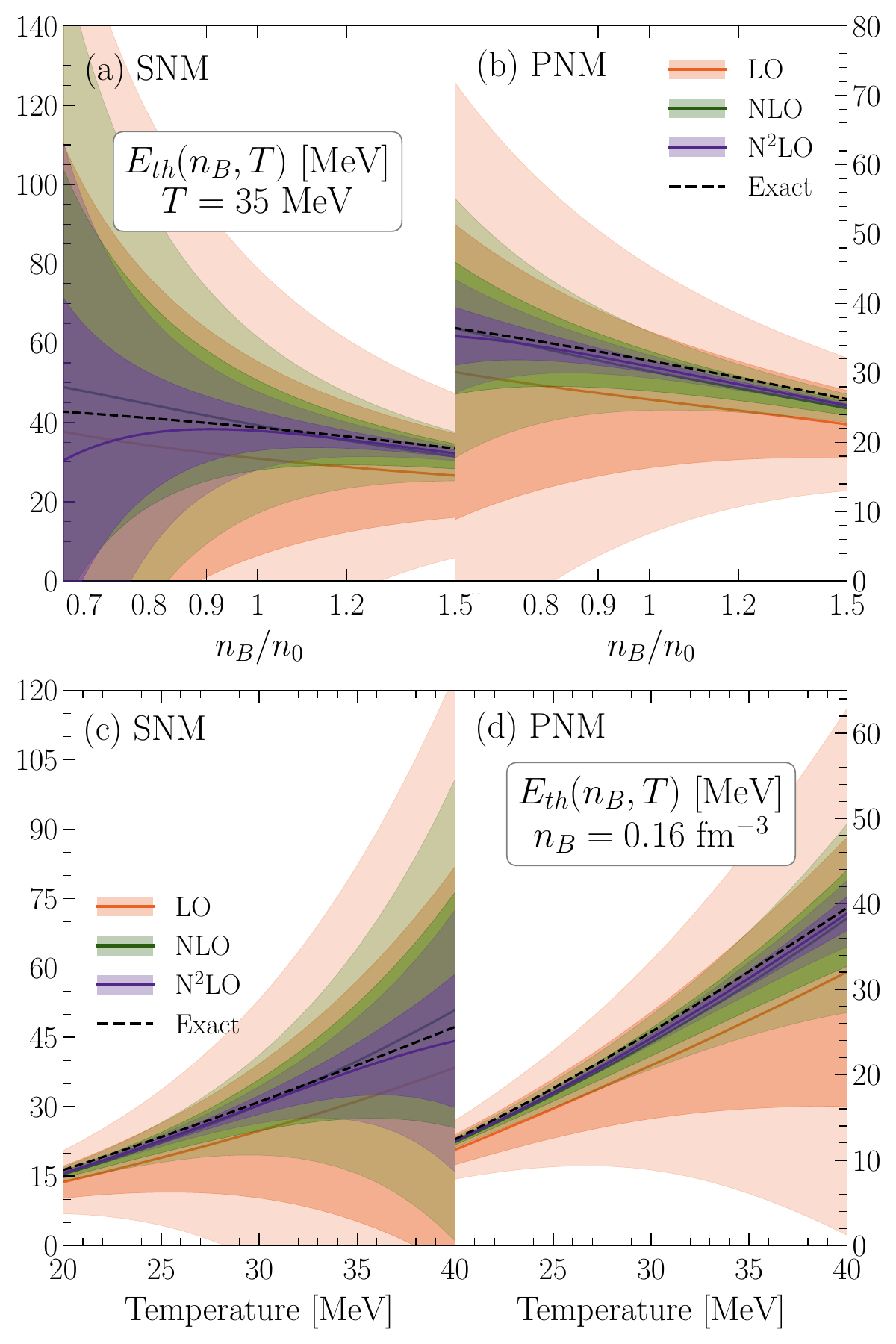}
    \caption{The thermal energy $E_{th}(n_B, T)$ for SNM and PNM in the Borel series, derived from the entropy density in Fig.~\ref{fig:entropy_cuts_borel}.}
    \label{fig:energy_cuts_borel}
\end{figure}

After performing the calibration to the known coefficients, we calculate the truncation error for each order in the Borel series and compare the results with the exact values, following Sec.~\ref{sec:fltresults}. We plot slices at $T= 35$ MeV and $n_B = 0.16$ fm$^{-3}$ in Figs.~\ref{fig:entropy_cuts_borel} and~\ref{fig:energy_cuts_borel} for PNM and SNM. As shown in Figs.~\ref{fig:entropy_cuts_borel}(a) and ~\ref{fig:entropy_cuts_borel}(b), the Borel resummed series achieves remarkable accuracy at low densities at both NLO and \N2LO. This is in stark contrast with the behaviour we saw in Figs.~\ref{fig:entropycuts} and~\ref{fig:cut_temp_energy} at $T = 15$ MeV. At $T=35 \MeV$, the normal series is unusable while the Borel resummed series produces accurate results. Below $Q = 0.45$, the Borel resummed series starts to perform worse than the normal series evaluated at NLO and by $Q = 0.33$, the error estimate becomes unreliable. This is acceptable as the Borel series is tuned to produce reliable results at high temperature only. 

\begin{figure}[t]
    \centering
    \includegraphics[width=\linewidth]{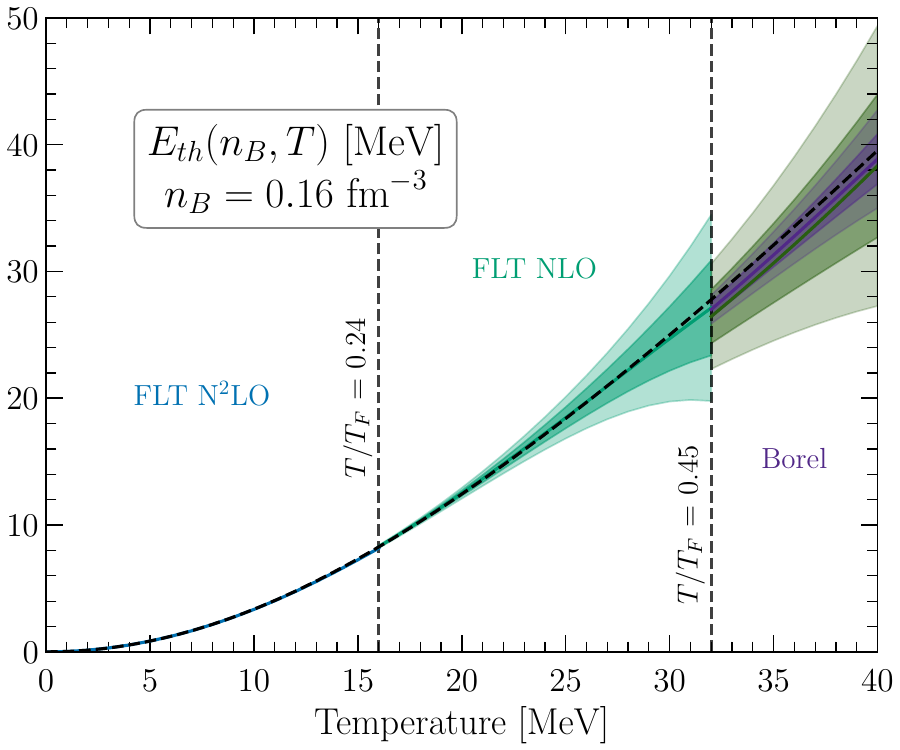}
    \caption{Thermal energy for PNM at nuclear density, using each of the recommended schemes at each value of the temperature. (see Table~\ref{tab:whichmethod}).}
    \label{fig:master_plot}
\end{figure}

Examining Figs.~\ref{fig:entropy_cuts_borel}(c) and~\ref{fig:entropy_cuts_borel}(d), we see an agreement with the exact result at all temperatures and densities where we recommend the use of the Borel resummed series, with some deviations from the exact result as one progresses to higher temperatures. These deviations are, however, captured by the uncertainty bands at \N2LO so long as $Q \gtrsim 0.33$ and by the NLO uncertainty at all temperatures. Figure~\ref{fig:master_plot} gives a summary of results for the thermal energy in PNM at nuclear density, evaluated using the recommended scheme for each temperature. The methods agree at the relevant boundaries and the mean prediction closely tracks the exact result even at the highest temperatures probed. In a practical simulation, it may be advantageous to use some interpolation scheme at these boundaries. Since the Borel resummation is reliable down to $Q \simeq 0.33$ and NLO and \N2LO of the regular series agree at $Q \simeq 0.24$ (cf. Fig.~\ref{fig:entropycuts}), interpolating at these boundaries poses little theoretical challenge.

\section{Summary and outlook}\label{sec:outlook}

We have computed the \N2LO extension to the Sommerfeld expansion of Fermi liquid theory, giving all corrections up to $\mathcal{O}(T^5)$ and significantly reducing uncertainty in finite temperature observables due to truncation error. At the highest temperatures of interest for CCSNe and BNS mergers, asymptotic features of this expansion become apparent and errors calculated in conventional FLT cannot be trusted. In this case, we employ a resummed series with a conformal remapping wherein temperature poles are moved outside of the neighbourhood of integration. Here we also employ the remainder corrections to FLT that were not included via the Sommerfeld expansion, through $\mathcal{O}(T^5)$. The resummed series with these corrections gives trustworthy results for the entire neutron star core up to $T \simeq$ 40 MeV. In Table~\ref{tab:whichmethod}, we summarize what methods to employ in each regime.

\begin{table}[t]
\renewcommand{\arraystretch}{2}
    \caption{Temperature ranges in which each approximation presented in this work should be employed.}
    \label{tab:whichmethod}
    \setlength{\tabcolsep}{20pt}
    \begin{ruledtabular}
    \begin{tabular}{cc}
         Condition & Method \\
        \hline
        \hline 
        $T / T_F < 0.24$ & \N2LO FLT \\
        $0.24 < T / T_F < 0.45$ & NLO FLT  \\
        $0.45 < T / T_F \lesssim 0.7$ & \N2LO, NLO Borel  \\
        $T / T_F \gtrsim 0.7$ & Breakdown 
    \end{tabular}
    \end{ruledtabular}
\end{table}

We employed the BUQEYE truncation error model to quantify the uncertainty from missing higher-order terms in the Sommerfeld expansion in both the FLT and Borel series. The BUQEYE model is able to describe these uncertainties and produces consistent error bands for LO, NLO, and \N2LO in both cases. We do note that the geometric scaling required for the BUQEYE model to be highly accurate is not completely met here, leading to an overall slightly overestimated variance, but rectifying this would require reworking the BUQEYE model or employing a different uncertainty framework, and we leave such investigations for other studies. Improvement within the BUQEYE model of the 2D GP used for UQ of the Borel series could be facilitated by employing truly non-stationary kernels (e.g. change-surface kernels~\cite{Lee:2026pci}) instead of the input space warping we are using in the Borel truncation assessment; this could be examined in a future work as well.

Through \N2LO, the FLT expansion reproduces the two-loop entropy density and thermal energy in both SNM and PNM up to $T/T_F \simeq 0.24$, with NLO remaining preferable up to $T/T_F \simeq 0.45$. This breakdown is not a loss of degeneracy but a consequence of the factorial growth, $(2k+1)!/8^k$, of the Sommerfeld coefficients, which prevents $(T/T_F)^2$ from acting as a geometric expansion parameter at high temperature. Even so, the calibrated BUQEYE bands cover the exact results where the expansion holds, with mildly conservative uncertainties overall.

The Borel resummation with conformal remapping restores geometric convergence, with effective expansion parameter $Q \simeq 0.133 + 0.657\,(T/T_F)^2$. Once the $\calT_n$ corrections are included, its bands follow the exact results up to $T=40$~MeV, where the standard series is unusable, although it does not reach $T \sim T_F$ and breaks  down for $T/T_F \gtrsim 0.7$. Because the three schemes agree within uncertainties at their boundaries (Table~\ref{tab:whichmethod}, Fig.~\ref{fig:master_plot}), simple interpolation between them yields a single uncertainty-quantified prescription for thermal properties from cold neutron stars to merger conditions. 

The results we present in this work can be used along with model calculations or \textit{ab initio} studies of hot nuclear matter to give a perturbative description of high temperature matter with controlled uncertainties. This will permit more expedient calculation of transport and sub-grid modelling of electromagnetic and neutrino physics in hot astrophysical environments. Future endeavours by this group will include employing the work presented here to compute properties of microscopic, finite temperature, $\beta$-equilibrated EOSs of interest for these applications.

\begin{acknowledgments}
We thank Madappa Prakash and Christian Drischler for insightful discussions and suggestions. We thank Xilin Zhang for providing the exact finite temperature calculations. We thank Dick Furnstahl and Xilin Zhang for a careful reading of our manuscript. A.C.S. warmly thanks the Facility for Rare Isotope Beams for its hospitality and encouragement during the completion of this work. The authors also thank Cass Kumamoto for her constant support in all of our endeavours. The work of M. K. was supported by the Network for Neutrinos, Nuclear Astrophysics, and Symmetries (N3AS) through the NSF Physics Frontier Center, Grant No. PHY-2020275. This work was performed in part at Aspen Center for Physics, which is supported by National Science Foundation grant PHY-2210452. 
\end{acknowledgments}

\appendix

\section{Formalism of FLT extension to \texorpdfstring{N$^2$LO}{N2LO}} \label{app:extensionfull}

As discussed in Sec.~\ref{sec:extensionN2LO}, we need to compute the fifth derivative of $\phi(y)$, as given below, along with the first and third derivatives which are taken from Ref.~\cite{Constantinou2014},
\begin{widetext}
\begin{align}
  \label{eq:fifthderivphi}
  \frac{d\phi}{dy} ={}& -\frac{T^2\calM^2 g}{p^3}\Bigg[1-p\Big(\gamma_1+\eta_1\Big)\Bigg],\\
  \frac{d^3\phi}{dy^3} ={}& -\frac{15T^4\calM^4 g}{p^7}\Bigg[1-p\Big(\frac{5}{3}\gamma_1+\eta_1\Big)+p^{2}\Big(\frac{11}{15}\gamma_1^2+\frac{22}{15}\gamma_1\eta_1+\frac{7}{15}\gamma_2
    +\frac{2}{5}\eta_2\Big)\nonumber \\
    &-p^{3}\Big(\frac{1}{15}\gamma_1^3+\frac{7}{15}\gamma_1^2\eta_1+\frac{4}{15}\gamma_1\gamma_2+\frac{2}{5}\gamma_1\eta_2+\frac{4}{15}\gamma_2\eta_1
    +\frac{1}{15}\gamma_3+\frac{1}{15}\eta_3\Big)\Bigg],\\
  \frac{d^5\phi}{dy^5} ={}& -\frac{945T^6\calM^6 g}{p^{11}}\Bigg[1-p\Big(\frac{7}{3}\gamma_1+\eta_1\Big)+p^{2}\Big(\frac{50}{27}\gamma_1^2+\frac{20}{9}\gamma_1\eta_1+\frac{2}{3}\gamma_2 +\frac{4}{9}\eta_2\Big)\nonumber \\
  &-p^{3}\Big(\frac{26}{45}\gamma_1^3+\frac{44}{27}\gamma_1^2\eta_1+\frac{122}{135}\gamma_1\gamma_2+\frac{8}{9}\gamma_1\eta_2+\frac{5}{9}\gamma_2\eta_1 
    +\frac{2}{15}\gamma_3+\frac{1}{9}\eta_3\Big) \nonumber \\
    &+p^{4}\Big(\frac{19}{315}\gamma_1^4+\frac{416}{945}\gamma_1^3\eta_1+\frac{62}{189}\gamma_1^2\gamma_2+\frac{34}{63}\gamma_1^2\eta_2
    +\frac{599}{945}\gamma_1\gamma_2\eta_1+\frac{46}{315}\gamma_1\gamma_3+\frac{34}{189}\gamma_1\eta_3+\frac{79}{945}\gamma_2^2+\frac{11}{63}\gamma_2\eta_2\nonumber \\
    &+\frac{3}{35}\gamma_3\eta_1 +\frac{16}{945}\gamma_4+\frac{1}{63}\eta_4\Big)\nonumber \\
    &-p^{5}\Big(\frac{1}{945}\gamma_1^5+\frac{31}{945}\gamma_1^4\eta_1+\frac{26}{945}\gamma_1^3\gamma_2+\frac{2}{21}\gamma_1^3\eta_2
    +\frac{146}{945}\gamma_1^2\gamma_2\eta_1+\frac{32}{945}\gamma_1^2\gamma_3+\frac{13}{189}\gamma_1^2\eta_3+\frac{34}{945}\gamma_1\gamma_2^2+\frac{8}{63}\gamma_1\gamma_2\eta_2 \nonumber \\
    &+\frac{19}{315}\gamma_1\gamma_3\eta_1 +\frac{11}{945}\gamma_1\gamma_4+\frac{1}{63}\gamma_1\eta_4+\frac{34}{945}\gamma_2^2\eta_1+\frac{1}{63}\gamma_2\gamma_3+\frac{4}{189}\gamma_2\eta_3+\frac{1}{63}\gamma_3\eta_2 
    +\frac{2}{315}\gamma_4\eta_1+\frac{1}{945}\gamma_5+\frac{1}{945}\eta_5\Big)\Bigg].
\end{align}
\end{widetext}
where $\phi=T\calM g/p$, $d/dy=T\,d/d\epsilon$, $\gamma_n=\calM^{(n)}/\calM$ and $\eta_n=g^{(n)}/g$.

The number density of single-species fermions with $\nu$ internal degrees of freedom in 3 dimensions is
\begin{equation}
n = \frac{\nu}{2\pi^2}\int dp~\frac{p^2}{1+\exp\left(\frac{\epsilon-\mu}{T}\right)} \,,
\label{den-int}
\end{equation}
with $g(p) = p^2$ in this work. Using the Sommerfeld expansion of Eq.~\eqref{eq:sommerfeldexpansion} and the derivatives from above we get the number density as a function of the Fermi momentum $p_{\mu}$, evaluated at $\epsilon=\mu$. This is given by
\begin{widetext}
\begin{align}
  \label{eq:n2lonumberdensity}
  n(p_\mu) = \frac{\nu}{2\pi^2}\Bigg\{&\frac{p_\mu^3}{3}+\frac{\pi^2}{6}\frac{T^2\calM_\mu^2}{p_\mu}\Big[1+p_\mu\gamma_1\Big]
  +\frac{7\pi^4}{120}\frac{T^4\calM_\mu^4}{p_\mu^5}\Big[1-\frac{7}{3}p_\mu\gamma_1+p_\mu^{2}\Big(\gamma_1^2+\frac{1}{3}\gamma_2\Big)+p_\mu^{3}\Big(\frac{1}{3}\gamma_1^3+\frac{4}{3}\gamma_1\gamma_2+\frac{1}{3}\gamma_3\Big)\Big] \nonumber \\
  &+\frac{31\pi^6}{16}\frac{T^6\calM_\mu^6}{p_\mu^9}\Bigg[\frac{1}{9}-\frac{1}{3}p_\mu\gamma_1+p_\mu^{2}\Big(\frac{62}{189}\gamma_1^2+\frac{2}{21}\gamma_2\Big)-p_\mu^{3}\Big(\frac{106}{945}\gamma_1^3+\frac{104}{945}\gamma_1\gamma_2 
    +\frac{2}{315}\gamma_3\Big)\nonumber \\
    &+p_\mu^{4}\Big(\frac{1}{189}\gamma_1^4-\frac{2}{105}\gamma_1^2\gamma_2-\frac{8}{315}\gamma_1\gamma_3-\frac{11}{945}\gamma_2^2-\frac{4}{945}\gamma_4\Big) \nonumber \\
    &+p_\mu^{5}\Big(\frac{1}{945}\gamma_1^5+\frac{26}{945}\gamma_1^3\gamma_2+\frac{32}{945}\gamma_1^2\gamma_3+\frac{34}{945}\gamma_1\gamma_2^2+\frac{11}{945}\gamma_1\gamma_4+\frac{1}{63}\gamma_2\gamma_3
    +\frac{1}{945}\gamma_5\Big)\Bigg]\Bigg\}+\mathcal{O}(T^8).
\end{align}
\end{widetext}
We need to perturbatively invert for $p_\mu$ in terms of the Fermi momentum $p_F$ through $\mathcal{O}(T^4)$. Expanding momentum in a perturbative series and recasting number density, we obtain
\begin{align}
    p_\mu &= p_F + p_1 + p_2; \\
    n(p_\mu) &= n_0(p_\mu) + n_1(p_\mu) + n_2(p_\mu).
\end{align}
Taylor expand $n(p_\mu)$ and insert the expansion for $p_\mu$ to get
\begin{align}
    \label{eq:klwnumberdensityn2lo}
    n(p_\mu) \simeq~& n_0(p_F) + (p_1 + p_2)n'_0(p_F) + \frac{(p_1 + p_2)^2}{2!}n''_0(p_F) \nonumber \\ 
    &+ n_1(p_F) + (p_1 + p_2) n'_1(p_F) + \frac{(p_1 + p_2)^2}{2!}n''_1(p_F) \nonumber \\ 
    &+ n_2(p_F) + (p_1 + p_2) n'_2(p_F) + \frac{(p_1 + p_2)^2}{2!}n''_2(p_F).
\end{align}
We then ``power count" the terms to determine which contribute at LO, NLO, and N$^2$LO, discarding terms corresponding to higher order effects. This leaves the full inversion through N$^2$LO,
\begin{align}
  \label{eq:perturbativeinversionn2lo}
  p_\mu \simeq p_F\Bigg\{&1-\frac{\pi^2}{6}\frac{T^2m^{*2}}{p_F^4}\Big[1+p_F\gamma_1\Big] \nonumber \\
  &-\frac{41\pi^4}{360}\frac{T^4m^{*4}}{p_F^8}\Bigg[1-\frac{39}{41}p_F\gamma_1+p_F^{2}\Big(\frac{1}{41}\gamma_1^2 \nonumber \\
    &-\frac{3}{41}\gamma_2\Big)-p_F^{3}\Big(\frac{3}{41}\gamma_1^3-\frac{18}{41}\gamma_1\gamma_2
    -\frac{7}{41}\gamma_3\Big)\Bigg]\Bigg\},
\end{align}
where $m^*=\calM(p_F)$.

Once we have obtained this result, we need to employ it in the calculation of the entropy density, $s(n_B, T)$. To begin we first define the entropy density as in Eq.~\eqref{eq:entdensn2logeneral}, and equate energy density and chemical potential at the Fermi surface to get the expanded version in Eq.~\eqref{eq:entropydensityusingmu}, which we show again below:
\begin{align}
    s(p) = \frac{1}{T} \Bigg\{ &\frac{5\nu}{12\pi^2 m} \int p^4 f(p) dp  - n\frac{p_\mu^2}{2m} + \frac{\nu}{2\pi^2} \nonumber \\ 
    &\times \int dp~p^2 f(p) \left[ R(p) - R(p_\mu) + \frac{p}{3}\frac{dR(p)}{dp} \right] \Bigg\}.
\end{align}
To simplify this expression, we use the Sommerfeld expansion; however, we first need to define what $g(p)$ is. In this case, we can split the entropy density into two parts, and define $g_1(p)$ and $g_2(p)$ as
\begin{align}
    g_{1}(p) &= \frac{5}{6m} p^4 - \frac{p_{\mu}^2}{2m}p^2;\nonumber \\
    g_{2}(p) &= p^2 \left(R(p) - R(p_\mu) + \frac{p}{3}\frac{dR(p)}{dp}\right).
\end{align}
Using these and the expression for the Sommerfeld expansion in the entropy density above, we obtain
\begin{widetext}
\begin{align}
  s(p_\mu) \simeq{}& \nu \frac{1}{6}p_\mu\calM_\mu T- \nu \frac{7 \pi^2}{180}\frac{T^3\calM_\mu^3}{p_\mu^3}\Big[1-2p_\mu\gamma_1-p_\mu^{2}\Big(\gamma_1^2+\gamma_2\Big)\Big] \nonumber \\
  &-\nu \frac{31\pi^4}{336}\frac{T^5\calM_\mu^5}{p_\mu^7}\Bigg[1-\frac{8}{3}p_\mu\gamma_1+p_\mu^{2}\Big(2\gamma_1^2+\frac{2}{3}\gamma_2\Big)-p_\mu^{3}\Big(\frac{4}{15}\gamma_1^3+\frac{1}{15}\gamma_1\gamma_2 
    -\frac{1}{15}\gamma_3\Big) \nonumber\\
    &-p_\mu^{4}\Big(\frac{1}{15}\gamma_1^4+\frac{11}{15}\gamma_1^2\gamma_2+\frac{7}{15}\gamma_1\gamma_3+\frac{4}{15}\gamma_2^2+\frac{1}{15}\gamma_4\Big)\Bigg]+\mathcal{O}(T^7).
\end{align}
\end{widetext}

We can further simplify this to give us the entropy density defined at the Fermi surface by using the perturbative expansion we derived for the momentum $p_\mu$ above. We do this by identifying which terms will contribute at which order once this expansion has been inserted. At the LO term in the entropy density, we can insert the full perturbative expression for $p_\mu$ through N$^2$LO and remain at most $\mathcal{O}(T^5)$ overall. At NLO in the entropy density, we can only insert the LO term of the $p_\mu$ expansion, but this will contribute to both NLO and N$^2$LO in the final result of the entropy density. Finally, at N$^2$LO we can only insert the LO of the $p_\mu$ expansion. After expanding and then removing all terms beyond N$^2$LO ($\mathcal{O}(T^5)$), we obtain, for the entropy density through N$^2$LO, Eq.~\eqref{eq:entdensfullterms} in the main text,
\begin{widetext}
\begin{align}
  \label{eq:entdensfullterms}
  s(p_F,T) \simeq{}& \nu \frac{1}{6}p_Fm^*T-\nu \frac{\pi^2}{15}\frac{m^{*3}T^3}{p_F^3}\Big[1-\frac{1}{3}p_F \gamma_1 - \frac{1}{6} p_F^2 \gamma_1^2 - \frac{7}{12} p_F^2 \gamma_2\Big] \nonumber \\
  &-\nu \frac{247\pi^4}{1890}\frac{m^{*5}T^5}{p_F^7}\Bigg[1 - \frac{521}{247} p_F \gamma_1 + \frac{249}{247} p_F^2 \gamma_1^2 + \frac{243}{494}p_F^2 \gamma_2 - \frac{8}{247} p_F^3 \gamma_1^3  + \frac{54}{247} p_F^3 \gamma_1 \gamma_2 + \frac{30}{247} p_F^3 \gamma_3 \\ &- \frac{2}{247} p_F^4 \gamma_1^4 - \frac{135}{494} p_F^4 \gamma_1^2 \gamma_2 - \frac{93}{494} p_F^4 \gamma_2^2 - \frac{63}{247} p_F^4 \gamma_1 \gamma_3 - \frac{93}{1976} p_F^4 \gamma_4 \Bigg].
\end{align}
\end{widetext}

Furthermore, we can simplify that result using the level density parameter $a = \pi^2 m^*/(2 p_F^2)$ and number density to obtain Eq.~\eqref{eq:entdensn2lofull} in the main text, which we also repeat here,
\begin{align}
\label{eq:entropydensityapp}
    s(n_B, T) =~&2 a n_B T - \frac{16}{5\pi^2}a^3 n_B T^3(1-L_F) \nonumber \\ 
    &-\frac{7904}{315\pi^4}a^5 n_B T^5 (1 - Z_F),
\end{align}
where $L_F$ and $Z_F$ are defined as
\begin{align}
  \label{eq:ellfdef}
  L_F(n_B) = \frac{1}{3}p_F \gamma_1 + \frac{1}{6} p_F^2 \gamma_1^2 + \frac{7}{12} p_F^2 \gamma_2,
\end{align}
and 
\begin{equation}
\label{eq:zeefdef}
\begin{split}
    Z_F(n_B) = ~&\frac{521}{247} p_F \gamma_1 - \frac{249}{247} p_F^2 \gamma_1^2 - \frac{243}{494}p_F^2 \gamma_2 + \frac{8}{247} p_F^3 \gamma_1^3  \\ &- \frac{54}{247} p_F^3 \gamma_1 \gamma_2 - \frac{30}{247} p_F^3 \gamma_3 + \frac{2}{247} p_F^4 \gamma_1^4 \\ &+ \frac{135}{494} p_F^4 \gamma_1^2 \gamma_2 + \frac{93}{494} p_F^4 \gamma_2^2 + \frac{63}{247} p_F^4 \gamma_1 \gamma_3 \\ &+ \frac{93}{1976} p_F^4 \gamma_4.
\end{split}
\end{equation}
Here, $n_B$ contains all of the information about our species, i.e., the spin degeneracies $\nu/2$, and hence the above equations are now otherwise independent of the type of matter. We also remark here that our results in Eqs.~(\ref{eq:entropydensityapp}--\ref{eq:zeefdef}) include an expansion of $p_\mu$ to higher derivatives when replacing $\mathcal{M}_\mu$ with the effective mass at $p_F$ at NLO and \N2LO, which differs from the treatment of $p_\mu$ at NLO in Ref.~\cite{Constantinou2015}, where this expansion was neglected at NLO due to its small magnitude. We use Eqs.~(\ref{eq:entropydensityapp}--\ref{eq:zeefdef}) to compute our results for the entropy density in this work.

\section{Coefficients for Borel resummed series}
\label{app:coeffs}
Table~\ref{tab:coeffs} gives the coefficients for the even powers of the Borel resummed series after conformal remapping up to N$^5$LO with six digits of precision. For a concrete example, see Eq.~\eqref{eq:borelorders} in the main body of the text.
\begin{table*}[t]
\renewcommand{\arraystretch}{2}
    \setlength{\tabcolsep}{8pt}

    \caption{Coefficients up to N5LO for the Borel resummed series.}
    \label{tab:coeffs}
    \centering
    \begin{ruledtabular}
    \begin{tabular}{r|cccccc}
        Order & $t^0$ & $t^2$ & $t^4$ & $t^6$ & $t^8$ & $t^{10}$ \\
        \hline
        \hline 
        LO & $0.906376$ & & & & \\
        NLO & $0.0761555$ & $0.501083$ & & \\
        N2LO & $0.0130066$ & $0.256741$ & $0.168929$  \\
        N3LO & $3.09018 \times 10^{-3}$ & $0.121996$ & $0.200675$ & $0.0377253$ & & \\
        N4LO & $8.93724 \times 10^{-4}$ & $0.0588047$ & $0.174113$ & $0.0763748$ & $5.98246 \times 10^{-3}$ & \\
        N5LO & $2.95337 \times 10^{-4}$ & $0.0291486$ & $0.134253$ & $0.100954$ & $0.0177925$ & $7.09514 \times 10^{-4}$
    \end{tabular}
    \end{ruledtabular}
\end{table*}

\bibliographystyle{apsrev4-2}
\bibliography{refs_buqeye, bayesian_refs}
\end{document}